\documentclass[journal ]{new-aiaa}
\usepackage[utf8]{inputenc}
\usepackage{textcomp}

\usepackage{float}
\usepackage{algorithm}
\usepackage{algpseudocode}
\usepackage{graphicx}
\usepackage{amsmath}
\usepackage[version=4]{mhchem}
\usepackage{siunitx}
\usepackage{longtable,tabularx}
\title{Angles-Only Deep-Space Initial Orbit Determination: Branch-Point-Regularized Contour Integration}

\author{Sungmoon Choi \footnote{Assistant Professor, Department of Mechanical and Aerospace Engineering; sungmoon@nmsu.edu (Corresponding Author). Presented as Paper 2026-933 (Deep-Space Initial Orbit Determination from Angles-Only Measurements Without Prior Attitude or Distance Information) at the AAS/AIAA Astrodynamics Specialist Conference, Whistler, Canada, July 26-30, 2026.}}
\affil{New Mexico State University, Las Cruces, New Mexico 88003}

\author{
Simone Servadio\footnote{Assistant Professor, Department of Aerospace Engineering.},
}
\affil{Iowa State University, Ames, Iowa, 50011}

\author {David D. Lee\footnote{Assistant Professor, Department of Mechanical and Aerospace Engineering.}}
\affil{California State University, Long Beach, CA 90840}

\begin{document}

\maketitle

\begin{abstract}

This paper presents an initial-guess-free framework for angles-only deep-space navigation and initial orbit determination using contour integration with regularization near the branch point. The framework requires no prior knowledge of spacecraft position, velocity, distance, or attitude. The direct-distance contour-integral formulation recovers spacecraft-to-reference-body distances using the known ephemerides of three celestial bodies and body-frame line-of-sight measurements without requiring a pointwise initial guess. To mitigate numerical instability for roots near the branch point, a sine-based transformation is introduced to regularize the branch-point behavior and improve root-recovery robustness. Although trilateration produces mirror ambiguity during inertial-position reconstruction, a consistency test based on Wahba's problem and singular value decomposition substantially reduces the number of feasible position candidates but does not always yield a unique position. This remaining ambiguity may be associated with a small derivative magnitude of the underlying distance equation. When multiple inertial-position candidates remain, the attitude-based and position-based methods use multi-epoch measurements to distinguish among candidate position sequences. The Earth--Mars transfer analysis demonstrates the feasibility of the complete initial orbit determination framework and its robustness near the branch point. Two ill-conditioned geometries are also analyzed, demonstrating the applicability of the proposed method while revealing its sensitivity to local flatness and repeated roots.

\end{abstract}





\section{Introduction}

\lettrine{D}{eep}-space navigation has commonly relied on ground-based radiometric tracking, such as Doppler and range measurements, via the Deep Space Network (DSN), providing highly accurate navigation solutions~\cite{thornton2003radiometric}. Because ground-based navigation requires ground-station support and flight-dynamics teams, reliance on the DSN limits spacecraft autonomy and keeps operational costs high~\cite{franzese2021margo}. These limitations become particularly important for deep-space exploration architectures involving multiple spacecraft operating simultaneously or small, low-cost spacecraft. To reduce dependence on ground support, autonomous optical navigation has gained increasing attention. For example, Deep Space 1~\cite{bhaskaran2000deep-space1} and Deep Impact~\cite{kubitschek2007deep-impact} provided in-flight validation of autonomous onboard optical navigation. In recent studies, optical-navigation architectures have been investigated for interplanetary CubeSats~\cite{franzese2021margo} and deep-space missions~\cite{andreis2022onboard}.

Angles-only navigation is an attractive approach to autonomous navigation because line-of-sight (LOS) measurements can be obtained from onboard optical sensors without direct range measurements. Depending on mission geometries, observable targets may include the Sun, planets, moons, asteroids, and artificial objects. Previous studies have considered planetary centroid and apparent-diameter measurements~\cite{christian2015optical}, visible-planet measurements using star trackers~\cite{karimi2015interplanetary}, and measurements of natural or artificial targets in cislunar space~\cite{broschart2019kinematic} for angles-only navigation. The angles-only approach has also been validated for relative navigation in noncooperative rendezvous~\cite{damico2013noncooperative}. These studies demonstrate the applicability of angles-only navigation to various target objects and mission environments. However, these approaches typically require a priori attitude information to express body-frame LOS measurements in the inertial frame before estimating the spacecraft position.

A recent study formulates the angles-only deep-space navigation problem using a geometric approach~\cite{negrete2024geometric}. The approach reduces the position-determination problem to a scalar nonlinear equation for the spacecraft distance, $y_s$, from a reference body using the known ephemerides of three correctly identified celestial bodies and their LOS measurements. Once the distance is obtained, the inertial position is reconstructed through trilateration. A subsequent study analyzes the sign ambiguities arising from the trigonometric relations and presents a systematic procedure for resolving them~\cite{choi2026ambiguity}. The study also derives the analytical first derivative of the scalar equation for use in Newton's method, a computationally inexpensive approach suitable for onboard applications.

A preliminary conference version of this work introduced a contour-integral method based on the argument principle and contour moments to recover scalar roots~\cite{choi2026deep-space}. This approach eliminates the need for a pointwise initial guess and instead requires a specified root-search interval. That work also incorporates the angles-only deep-space navigation method into an initial orbit determination (IOD) procedure and presents multi-epoch methods to select the correct sequence of inertial-position candidates arising from trilateration ambiguity.

The scalar nonlinear equation for the spacecraft distance from a reference body can have multiple roots. An iterative solver may converge to only one of these roots. In addition, the solution may depend on the initial guess, which can lead to an unintended root or a failure to converge. In contrast, the contour-integral approach provides an attractive alternative. The argument principle provides the number and power sums of the enclosed roots via contour-integral expressions~\cite{ahlfors1979complex,delves1967zeros}. These contour integrals can be numerically evaluated using the trapezoidal rule along a periodically parameterized contour~\cite{delves1967zeros,lyness1967contour}. Therefore, the contour-integral approach can count roots, including their algebraic multiplicities, and recover them without a pointwise initial guess~\cite{delves1967zeros,kravanja2000zeros}.

Recently, contour-integral techniques have been applied to astrodynamics problems, including Kepler's equation~\cite{calvo2023kepler, calvo2024integral}, the computation of collinear Lagrange points~\cite{larsen2026contour}, and Lambert's problem~\cite{negrete2025lambert}. However, successful application of the argument principle requires the underlying function to be analytic on and within the contour and nonzero on the contour~\cite{ahlfors1979complex}. Algebraic branch points inside the contour violate this analyticity requirement, whereas branch points near the contour can cause numerical instability in the contour integration, leading to inaccurate results.

Further analysis of the direct-distance contour-integral approach presented in the preliminary conference version of this work~\cite{choi2026deep-space} reveals numerical sensitivity when the solution lies near the branch point. The formulation contains a square-root term with a branch point. As a root approaches the branch point, the associated derivative can become unbounded, making its numerical evaluation increasingly difficult. This can lead to inaccurate root counts even when feasible roots exist. Increasing the number of contour nodes may mitigate this sensitivity, but it does not remove the underlying branch-point challenge.

The present study addresses the branch-point challenge of the direct-distance contour-integral approach by introducing a sine-based variable transformation and reformulating the contour integration in the corresponding complex plane. The transformation regularizes the singular behavior and improves numerical robustness when a root lies near the branch point, while the exact endpoint remains excluded from the contour. The numerical stability of the direct-distance and transformed formulations is then systematically compared during root recovery. The proposed regularization preserves the underlying geometric problem and its feasible solutions.

Each recovered distance generally produces two inertial-position candidates through trilateration, one above and one below the plane containing the three observed bodies~\cite{fang1986trilateration}. The resulting mirror ambiguity remained unresolved in the previous study~\cite{choi2026ambiguity}. The present study evaluates these candidates by solving Wahba's problem using singular value decomposition (SVD), and the resulting Wahba residual is used to assess the consistency between the predicted and measured LOS vectors~\cite{wahba1965least-squares,markley1988svd}. This process can substantially reduce the number of inertial-position candidates without requiring additional measurements or a priori attitude information.

An inertial position cannot always be uniquely determined from the three LOS measurements at a single epoch. Therefore, multi-epoch measurements are used to distinguish the correct position sequence and resolve the candidate ambiguity for IOD. This study presents two methods. One is an attitude-based method, which selects the candidate sequence exhibiting the smallest attitude change between consecutive measurement epochs. The other is a position-based method, which evaluates the dynamical consistency of the reconstructed positions. Once the position sequence is chosen, Lambert's problem is solved to compute the corresponding velocities.

The main contributions of this study are summarized as follows. First, an initial-guess-free root-recovery framework within a specified search interval via contour integration is presented. Second, a sine-based transformation regularizes the singular behavior near the branch point and improves numerical robustness. Third, the Wahba/SVD consistency test mitigates the mirror ambiguity among the inertial-position candidates obtained through trilateration by assessing the consistency of each position-attitude candidate with the measured LOS vectors. Next, ill-conditioned geometries are analyzed to characterize geometry-dependent sensitivity associated with local flatness and repeated-root degeneracy. Finally, multi-epoch methods select the correct position sequence when multiple inertial-position candidates remain, after which Lambert's problem is solved to recover the corresponding velocities.

The remainder of this paper is organized as follows. Section~\ref{sec:2geometric_formulation} reviews the angles-only geometric formulation and its scalar nonlinear equation for distance. Sections~\ref{sec:3CI_root_recovery} and~\ref{sec:4BP_regularizedCI} present contour integration using the direct-distance approach and the branch-point-regularized transformation, respectively. Section~\ref{sec:5Candidate_IOD} describes inertial-position reconstruction from distance candidates, the Wahba/SVD consistency test, and the complete IOD procedure using attitude- and position-based methods to resolve single-epoch ambiguity. Section~\ref{sec:6results} analyzes deterministic and stochastic results for an Earth--Mars transfer trajectory, as well as ill-conditioned geometries. Finally, Section~\ref{sec:7conclusion} provides conclusions and discussion.

\section{Angles-Only Geometric Formulation}
\label{sec:2geometric_formulation}

This study extends the geometric formulation developed in the previous study~\cite{choi2026ambiguity} through contour-integral root recovery and a framework for initial orbit determination. This section briefly summarizes the root-finding formulation using angles-only measurements from that study. Three celestial bodies, denoted by $P_0$, $P_1$, and $P_2$, are assumed to be observed from the spacecraft; the bodies are correctly identified, and their ephemerides are known. Here, neither the spacecraft's distance nor its attitude is assumed to be known.

\begin{figure}[hbtp]
    \centering
    \includegraphics[width=3.25in]{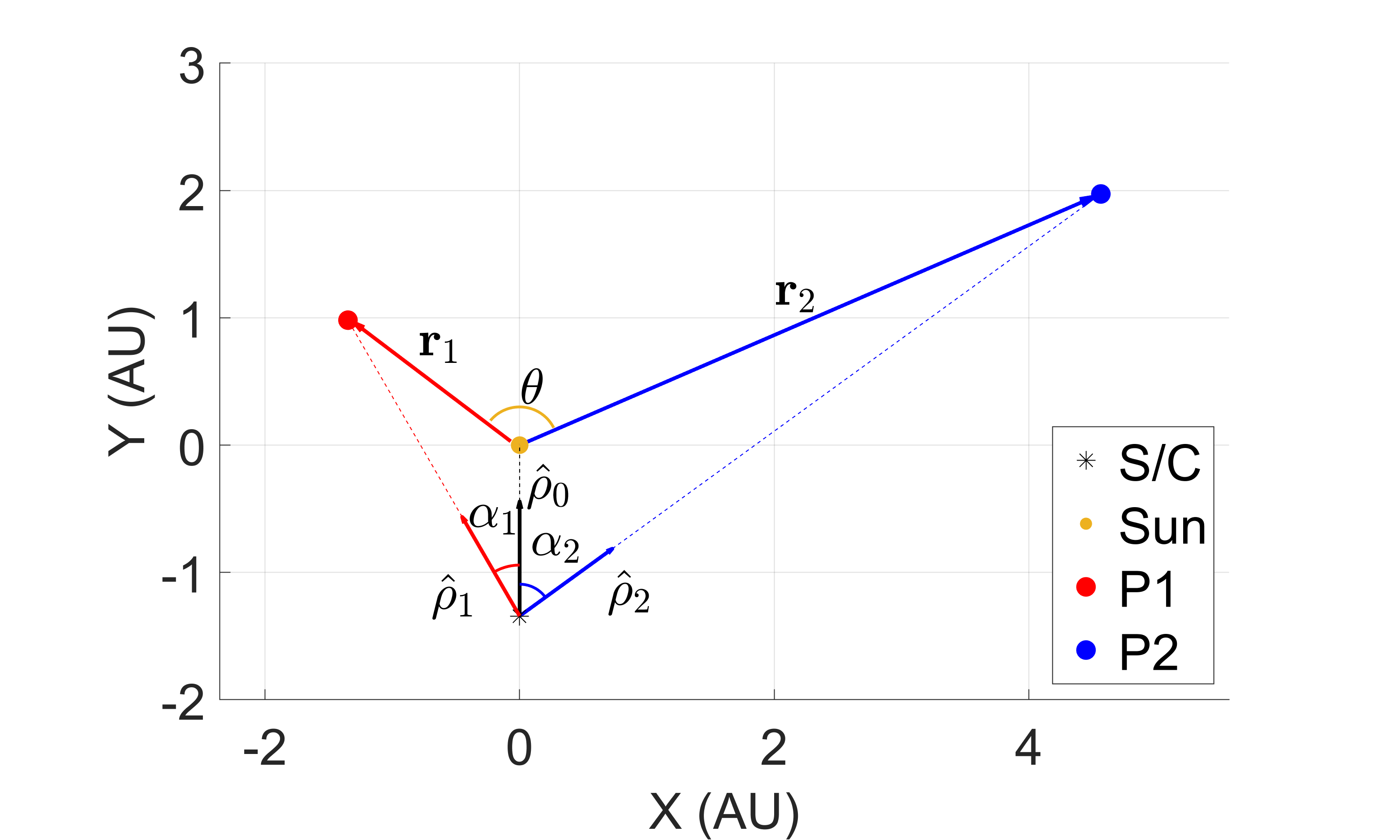}
    \caption{An example geometry of the Sun, $P_1$, $P_2$, and spacecraft~\cite{choi2026ambiguity}.}
    \label{Fig:geometry}
\end{figure}

Let $P_0$ denote the reference body and the origin of the selected inertial frame, and let S/C denote the spacecraft. In this study, $P_0$ is chosen as the Sun without loss of generality, as the geometric formulation is not restricted to the Sun as the reference body. The known position vectors from $P_0$ to two reference bodies $P_1$ and $P_2$ are denoted by $\mathbf{r}_1$ and $\mathbf{r}_2$, respectively. An example geometry is illustrated in Fig.~\ref{Fig:geometry}. Each distance is defined as $r_1=\|\mathbf{r}_1\|$ and $r_2=\|\mathbf{r}_2\|$. The angle $\theta$ between $\mathbf{r}_1$ and $\mathbf{r}_2$, measured at $P_0$ is given by
\begin{equation} \label{eq:theta}
    \cos\theta=\frac{\mathbf{r}_1 \cdot \mathbf{r}_2}{r_1r_2}.
\end{equation}

\begin{figure}[hbtp]
    \centering
    \includegraphics[width=3.25in]{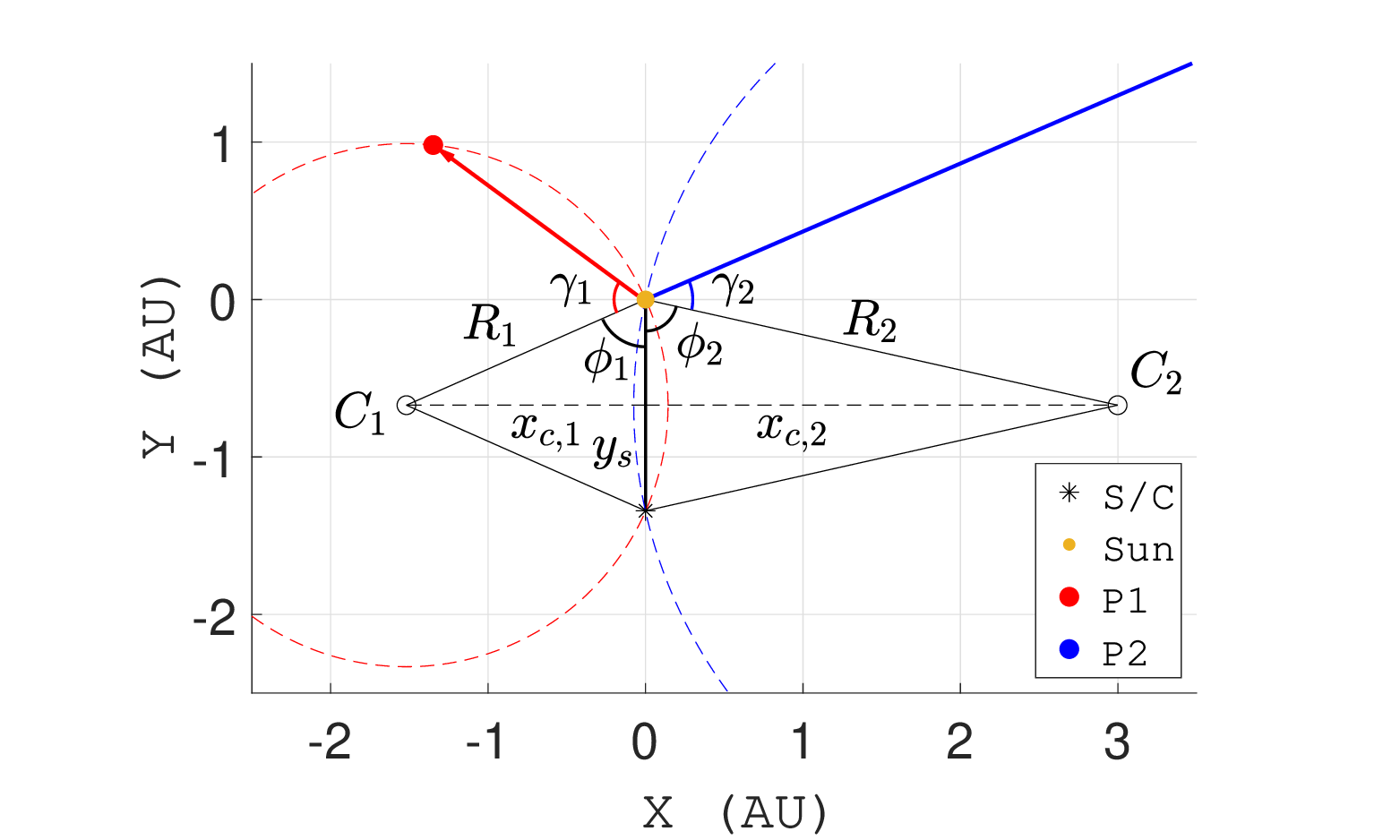}
    \caption{Projection onto the $XY$ plane of the circumcircles associated with the $P_0$--S/C--$P_1$ and $P_0$--S/C--$P_2$ observation planes~\cite{choi2026ambiguity}.}
    \label{Fig:loci}
\end{figure}

In Fig.~\ref{Fig:geometry}, three LOS unit vectors are expressed in the spacecraft body frame, where $\hat{\boldsymbol{\rho}}_0$, $\hat{\boldsymbol{\rho}}_1$, and $\hat{\boldsymbol{\rho}}_2$ point from the spacecraft toward $P_0$, $P_1$, and $P_2$, respectively. Although their inertial-frame representations depend on the unknown spacecraft attitude, their inner products remain invariant under rotation. Therefore, the attitude-invariant measurement angles $P_0$--S/C--$P_1$ and $P_0$--S/C--$P_2$, denoted by $\alpha_1$ and $\alpha_2$, are obtained from
\begin{equation} \label{eq:alpha}
\begin{aligned}
    \cos\alpha_1 &= \hat{\boldsymbol{\rho}}_{0} \cdot \hat{\boldsymbol{\rho}}_{1}, \\
    \cos\alpha_2 &= \hat{\boldsymbol{\rho}}_{0} \cdot \hat{\boldsymbol{\rho}}_{2}.
\end{aligned}
\end{equation}
The two observation planes defined by $P_0$--S/C--$P_1$ and $P_0$--S/C--$P_2$, with their corresponding circumcircles, are illustrated in Fig.~\ref{Fig:loci}. By the extended law of sines, the circumcircle radii are
\begin{equation} \label{eq:circumradii}
    R_i=\frac{r_i}{2\sin\alpha_i}, \qquad i\in\{1,2\}.
\end{equation}

In the previous study, the position-determination problem was first reduced to a scalar nonlinear equation to find the distance $y_s$ from the spacecraft to the reference body $P_0$. This distance corresponds to the spacecraft-to-Sun distance in Fig.~\ref{Fig:loci}. Because the line segment from the spacecraft to the Sun forms a common chord of both circumcircles, its length cannot be greater than the diameter of either circle. Therefore, the feasible range of $y_s$ is
\begin{equation} \label{eq:ys_physical_bound}
    0<y_s\leq 2R_{\min}, \qquad R_{\min}=\min(R_1,R_2).
\end{equation}

The unit normal vectors of the two observation planes are obtained from the LOS vectors as
\begin{equation} \label{eq:n1n2}
\begin{aligned}
    \hat{\mathbf{n}}_1 &= \frac{\hat{\boldsymbol{\rho}}_0 \times \hat{\boldsymbol{\rho}}_1}
                               {\left\|\hat{\boldsymbol{\rho}}_0\times\hat{\boldsymbol{\rho}}_1\right\|}, \\[4pt]
    \hat{\mathbf{n}}_2 &= \frac{\hat{\boldsymbol{\rho}}_2 \times \hat{\boldsymbol{\rho}}_0}
                               {\left\|\hat{\boldsymbol{\rho}}_2\times\hat{\boldsymbol{\rho}}_0\right\|}.
\end{aligned}
\end{equation}
The dihedral angle $B$ between the two observation planes is defined by
\begin{equation}
    \cos B = \hat{\mathbf{n}}_1 \cdot \hat{\mathbf{n}}_2, \qquad B\in[0,\pi].
    \label{eq:B}
\end{equation}
In Fig.~\ref{Fig:loci}, the two circumcircles are projected onto the $XY$ plane for visualization; coplanarity of the geometry is not assumed. For each circumcircle, define the angles $\phi_i$ and $\gamma_i$ through
\begin{equation}
     \cos\phi_i=\frac{y_s}{2R_i}, \qquad
     \sin\phi_i=\frac{\sqrt{4R_i^2-y_s^2}}{2R_i},
    \label{eq:phi_relations}
\end{equation}
\begin{equation}
     \cos\gamma_i=\frac{r_i}{2R_i}, \qquad
     \sin\gamma_i=\frac{\sqrt{4R_i^2-r_i^2}}{2R_i}.
    \label{eq:gamma_relations}
\end{equation}
The Sun-centered angle between the spacecraft and $P_i$ is expressed as
\begin{equation}
     \delta_i=s_{\phi_i}\phi_i+s_{\gamma_i}\gamma_i, \qquad s_{\phi_i},s_{\gamma_i}\in\{-1,+1\},
     \label{eq:delta_signed}
\end{equation}
where $s_{\phi_i}$ and $s_{\gamma_i}$ are sign variables that select the signs of $\phi_i$ and $\gamma_i$, respectively. The combination $s_{\phi_i}=s_{\gamma_i}=-1$ is infeasible because it produces a negative angle. Consequently, three sign choices remain for each $\delta_i$, resulting in nine sign combinations in total.

The spherical law of cosines applied to the three Sun-centered directions relates $\delta_1$, $\delta_2$, and $B$ through $\theta$ as
\begin{equation}
     \cos\theta = \cos\delta_1\cos\delta_2 - (\hat{\mathbf{n}}_1\cdot\hat{\mathbf{n}}_2) \sin\delta_1\sin\delta_2.
     \label{eq:spherical_constraint}
\end{equation}
Using Eqs.~\eqref{eq:phi_relations}--\eqref{eq:delta_signed}, define
\begin{align}
    P_i(y_s)&=y_sr_i-s_{\phi_i}s_{\gamma_i}\sqrt{4R_i^2-y_s^2}\sqrt{4R_i^2-r_i^2},
    \label{eq:Pi_def}\\
    Q_i(y_s)&=s_{\phi_i}r_i\sqrt{4R_i^2-y_s^2}+s_{\gamma_i}y_s\sqrt{4R_i^2-r_i^2},
    \label{eq:Qi_def}
\end{align}
for which $\cos\delta_i=P_i/(4R_i^2)$ and $\sin\delta_i=Q_i/(4R_i^2)$. The unknown distance is therefore governed by the nonlinear scalar equation
\begin{equation}
     f(y_s)=P_1(y_s)P_2(y_s)-Q_1(y_s)Q_2(y_s)(\hat{\mathbf{n}}_1\cdot\hat{\mathbf{n}}_2)-16R_1^2R_2^2\cos\theta=0.
     \label{eq:scalar_f_ys}
\end{equation}
For a specified sign combination, a candidate value of $y_s$ must be a positive real root of Eq.~\eqref{eq:scalar_f_ys} within the bound in Eq.~\eqref{eq:ys_physical_bound}.

Roots of the scalar equation for a given sign combination may not satisfy the remaining geometric constraint. To verify each candidate, a second constraint is obtained from the triangle formed by S/C--$P_1$--$P_2$. The S/C-centered angle between $P_1$ and $P_2$ is given by
\begin{equation}\label{eq:alpha3}
    \cos\alpha_3=\hat{\boldsymbol{\rho}}_{1}\cdot\hat{\boldsymbol{\rho}}_{2}.
\end{equation}
The distance from the S/C to $P_i$ is given by
\begin{equation}\label{eq:y1y2}
    y_i=2R_i\sin\delta_i.
\end{equation}
Because the distance between $P_1$ and $P_2$ is $r_3=\|\mathbf{r}_2-\mathbf{r}_1\|$, the corresponding geometric-consistency residual obtained from the law of cosines is
\begin{equation}\label{eq:D}
 D(y_s)=y_1^2+y_2^2-2y_1y_2\cos\alpha_3-r_3^2.
\end{equation}

Accordingly, feasible root candidates must satisfy both $f(y_s)=0$ and $D(y_s)=0$ in Eqs.~\eqref{eq:scalar_f_ys} and~\eqref{eq:D}. Once $y_s$ and its corresponding sign combination are determined, trilateration is used to reconstruct the inertial-position candidates. The inertial-position reconstruction is described in detail later in Section~\ref{sec:5Candidate_IOD}. A detailed derivation and analysis of the formulation summarized in this section are provided in the previous study~\cite{choi2026ambiguity}.

\section{Contour-Integral Root Recovery}
\label{sec:3CI_root_recovery}

The previous geometric formulation using angles-only measurements reduces the navigation problem to the nonlinear scalar root-finding problem in Eq.~\eqref{eq:scalar_f_ys}. For the nine possible sign combinations, this equation can be written as
\begin{equation}
    f_{\ell}(y_s)=0, \qquad \ell=1,\ldots,9,
    \label{eq:branch_scalar_equations}
\end{equation}
where $f_{\ell}$ denotes the scalar function in Eq.~\eqref{eq:scalar_f_ys} evaluated using the $\ell$th of the nine sign combinations. The previous study presented a systematic procedure for selecting the appropriate sign combination~\cite{choi2026ambiguity}. The equation was then solved using Newton's method, which requires a pointwise initial guess for $y_s$. Although a coarse estimate was sufficient for the examples considered, the recovered root could depend on the selected initial guess when multiple roots exist.

A preliminary conference version of this work introduced the direct contour-integral formulation for recovering roots within a specified interval without requiring a pointwise initial guess~\cite{choi2026deep-space}. The method therefore requires a user-specified search interval:
\begin{equation}
    y_s\in[y_{\min},y_{\max}], \qquad 0<y_{\min}<y_{\max}.
    \label{eq:ys_search_interval}
\end{equation}

\subsection{Direct-\texorpdfstring{$y_s$}{ys} Contour-Integral Formulation}

For each sign combination, an elliptical contour $\mathcal{C}_y$ is constructed in the complex-$y_s$ plane as
\begin{equation}
\begin{aligned}
    z_y(\xi) &= c_y+a_y\cos(2\pi\xi) +\mathrm{i}b_y\sin(2\pi\xi),\\
    \frac{dz_y}{d\xi} &= -2\pi a_y\sin(2\pi\xi) +\mathrm{i}2\pi b_y\cos(2\pi\xi),
    \qquad 0\leq\xi\leq1,
\end{aligned}
\label{eq:ys_contour}
\end{equation}
where
\begin{equation}
    c_y=\frac{y_U+y_L}{2}, \qquad
    a_y=\frac{y_U-y_L}{2}, \qquad
    b_y=\beta a_y.
    \label{eq:ys_contour_parameters}
\end{equation}
The parameter $\beta$ controls the aspect ratio of the contour and is set to $0.05$ in the present implementation. Here, $y_L$ and $y_U$ denote the lower and upper contour bounds, respectively. The lower bound is typically set to $y_L=y_{\min}$. Based on geometrical feasibility, the upper bound is restricted by $y_U\leq\min(y_{\max},2R_{\min})$. For the direct-$y_s$ formulation, when $2R_{\min}$ limits the upper bound, a small margin is required to keep the branch point outside the contour, as described in the following subsection.

Provided that $f_{\ell}(z_y)$ from Eq.~\eqref{eq:branch_scalar_equations} is analytic on and within the contour and nonzero on the contour, the argument principle gives the number of enclosed roots, including multiplicity, as~\cite{ahlfors1979complex,delves1967zeros} 
\begin{equation}
    N_{f_{\ell}} = \frac{1}{2\pi\mathrm{i}}\oint_{\mathcal{C}_y}
    \frac{f_{\ell}'(z_y)}{f_{\ell}(z_y)}\,dz_y.
    \label{eq:argument_principle_ys}
\end{equation}
Numerically, the contour is discretized using $N$ nodes, and Eq.~\eqref{eq:argument_principle_ys} is evaluated using the trapezoidal rule \cite{delves1967zeros,lyness1967contour}. 
Because quadrature and roundoff errors may introduce a small imaginary component, the implemented root count is
\begin{equation}
    \widehat{N}_{f_\ell} = \operatorname{round} \left[ \operatorname{Re} \left(
    \frac{1}{2\pi\mathrm{i}} \oint_{\mathcal{C}_y} \frac{f_{\ell}'(z_y)}{f_{\ell}(z_y)}\,dz_y
    \right) \right].
    \label{eq:numerical_root_count}
\end{equation}
Sign combinations for which $\widehat{N}_{f_\ell}=0$ are discarded.

The enclosed roots are reconstructed using the following derivative-free contour moments~\cite{austin2014numerical}:
\begin{equation}
    I_p^{(y)} = \oint_{\mathcal{C}_y} \frac{z_y^p}{f_{\ell}(z_y)} \,dz_y, \qquad p=0,1,2,3,
    \label{eq:ys_cauchy_moments}
\end{equation}
where $I_p^{(y)}$ denotes the $p$th-order contour moment. When one root is enclosed ($N_{f_\ell}=1$), it is recovered as
\begin{equation}
    y_s = \frac{I_1^{(y)}}{I_0^{(y)}}.
    \label{eq:single_root_recovery}
\end{equation}
For two enclosed roots ($N_{f_\ell}=2$), let
\begin{equation}
\begin{aligned}
    S &= y_s^{(1)}+y_s^{(2)} =
    \frac{I_0^{(y)}I_3^{(y)} - I_1^{(y)}I_2^{(y)}}
         {I_0^{(y)}I_2^{(y)} - \left(I_1^{(y)}\right)^2},\\
    P & =y_s^{(1)}y_s^{(2)} =
    \frac{ I_1^{(y)}I_3^{(y)} - \left(I_2^{(y)}\right)^2}
         { I_0^{(y)}I_2^{(y)} - \left(I_1^{(y)}\right)^2},
\end{aligned}
\label{eq:two_root_coefficients}
\end{equation}
so that the two roots are then recovered as
\begin{equation}
    y_s^{(1,2)} = \frac{S\pm\sqrt{S^2-4P}}{2}.
    \label{eq:two_root_recovery}
\end{equation}
If the contour encloses a double root ($N_{f_\ell}=2$), Eq.~\eqref{eq:two_root_recovery} yields $y_s^{(1)}=y_s^{(2)}$. The present implementation reconstructs at most two roots for each sign combination. Recovering more than two roots would require higher-order moments~\cite{austin2014numerical}.

Finally, the recovered candidates are evaluated using the geometric consistency residual in Eq.~\eqref{eq:D}. A candidate is retained when it additionally satisfies $\left|D(y_s)\right|<\varepsilon_D$, where $\varepsilon_D$ is a tolerance. Consequently, the contour integral yields roots of $f_\ell$, whereas the residual identifies the roots that also satisfy the three-body observation geometry.

\subsection{Branch-Point Limitation}

The direct contour-integral formulation in $y_s$ contains the following square-root terms and their derivatives:
\begin{align}
    \chi_i(y_s) &= \sqrt{4R_i^2-y_s^2},
    \label{eq:square_root_terms}\\
    \frac{d\chi_i}{dy_s} &= -\frac{y_s}{\sqrt{4R_i^2-y_s^2}}.
    \label{eq:square_root_derivative}
\end{align}
The square-root functions $\chi_i(y_s)$ have branch points at $y_s=\pm 2R_i$ in the complex plane. Among the positive branch points, the smallest one, $y_b=2R_{\min}$, limits the upper bound of the feasible domain. When a solution approaches $y_b$ from within the feasible domain, the derivative of Eq.~\eqref{eq:branch_scalar_equations}, $df_{\ell}/dy_s$, can become unbounded. Consequently, the argument-principle integrand $f_{\ell}'(z_y)/f_{\ell}(z_y)$ in Eq.~\eqref{eq:argument_principle_ys} becomes difficult to evaluate numerically.

In the direct-$y_s$ complex plane, the effective contour bounds are empirically selected as
\begin{equation}
    y_L=y_{\min}, \qquad y_U=\min\left(y_{\max},\,(1-\varepsilon_b)2R_{\min}\right),
    \qquad 0<\varepsilon_b\ll1,
    \label{eq:direct_margin}
\end{equation}
where $\varepsilon_b>0$ prevents the contour from reaching or enclosing the branch point. This introduces a tradeoff. A large margin can exclude feasible roots located near $2R_{\min}$, whereas a very small margin places the contour so close to the branch point that the numerical root count may become inaccurate. Increasing the number of contour nodes can mitigate this issue for a fixed margin, but it does not remove the underlying branch-point limitation.

If the branch point lies on or inside the contour, the analyticity assumptions required by the argument principle are violated. Therefore, recovering roots very close to the branch point remains numerically challenging in the direct-$y_s$ formulation. This limitation motivates a transformation of the complex integration variable.

\section{Branch-Point-Regularized Contour Integration}
\label{sec:4BP_regularizedCI}

A sine-based variable transformation is presented in this section to regularize the square-root behavior near the branch point. The objective is not to change the fundamental equation in Eq.~\eqref{eq:branch_scalar_equations}, but to introduce another variable that keeps the derivative of $f_\ell(y_s)$ with respect to the transformed variable finite near the branch point.

\subsection{Variable Transformation}

The spacecraft-Sun distance $y_s$ is transformed as
\begin{equation}
    y_s = 2R_{\min}\sin u, \qquad \frac{dy_s}{du} = 2R_{\min}\cos u.
    \label{eq:u_transformation}
\end{equation}
The positive feasible domain of $y_s$ becomes $0<u<\pi/2$. The exact branch point $y_s=2R_{\min}$, corresponding to $u=\pi/2$, remains excluded. At this branch point, $dy_s/du=0$, so the transformation is not locally invertible. In addition, a root must not lie on the contour. Therefore, the effective contour bounds for this transformation are selected as
\begin{equation}
    y_L=y_{\min}, \qquad
    y_U=\min\left(y_{\max},\,2R_{\min}-\varepsilon\right), \qquad 0<\varepsilon\ll1,
    \label{eq:u_endpoint_margin}
\end{equation}
where $\varepsilon$ is a small positive margin. This margin can be selected on the order of machine precision, in contrast to the larger empirical margin required by the direct-$y_s$ formulation in Eq.~\eqref{eq:direct_margin}.

The effective distance interval $[y_L, y_U]$ is mapped into the $u$ plane through
\begin{equation}
    u_L = \sin^{-1}\left(\frac{y_L}{2R_{\min}}\right),\qquad
    u_U = \sin^{-1}\left(\frac{y_U}{2R_{\min}}\right).
    \label{eq:u_bounds}
\end{equation}
The square-root term associated with the upper bound in Eq.~\eqref{eq:square_root_terms} becomes
\begin{equation}
    \sqrt{4R_{\min}^2-y_s^2} = 2R_{\min}\cos u.
    \label{eq:regularized_radical}
\end{equation}
Its derivative with respect to the transformed variable $u$ is
\begin{equation}
    \frac{d}{du} \left(2R_{\min}\cos u\right) =-2R_{\min}\sin u,
    \label{eq:regularized_radical_derivative}
\end{equation}
which remains finite as $u\rightarrow\pi/2$. The derivative singularity in Eq.~\eqref{eq:square_root_derivative} is therefore regularized in the transformed complex-$u$ plane.

\subsection{Contour Integration in the complex-\texorpdfstring{$u$}{u} Plane}

For each sign combination, define the transformed scalar function
\begin{equation}
    g_{\ell}(u) = f_{\ell}\left(2R_{\min}\sin u\right).
    \label{eq:transformed_function}
\end{equation}
The derivative $dg_{\ell}/du$ is derived analytically by applying the chain rule to the $P_i$ and $Q_i$ expressions defined in Eqs.~\eqref{eq:Pi_def} and~\eqref{eq:Qi_def} under the transformation in Eq.~\eqref{eq:u_transformation}. Equivalently, it satisfies
\begin{equation}
    \frac{dg_{\ell}}{du} = \frac{df_{\ell}}{dy_s} \frac{dy_s}{du}.
    \label{eq:transformed_derivative_chain}
\end{equation}
Although $df_{\ell}/dy_s$ can become unbounded near the branch point, the chain-rule factor $dy_s/du=2R_{\min}\cos u$ cancels this potential divergence, so the transformed derivative $dg_{\ell}/du$ remains finite.

\begin{figure*}[hbtp]
    \centering
    \includegraphics[width=\textwidth]{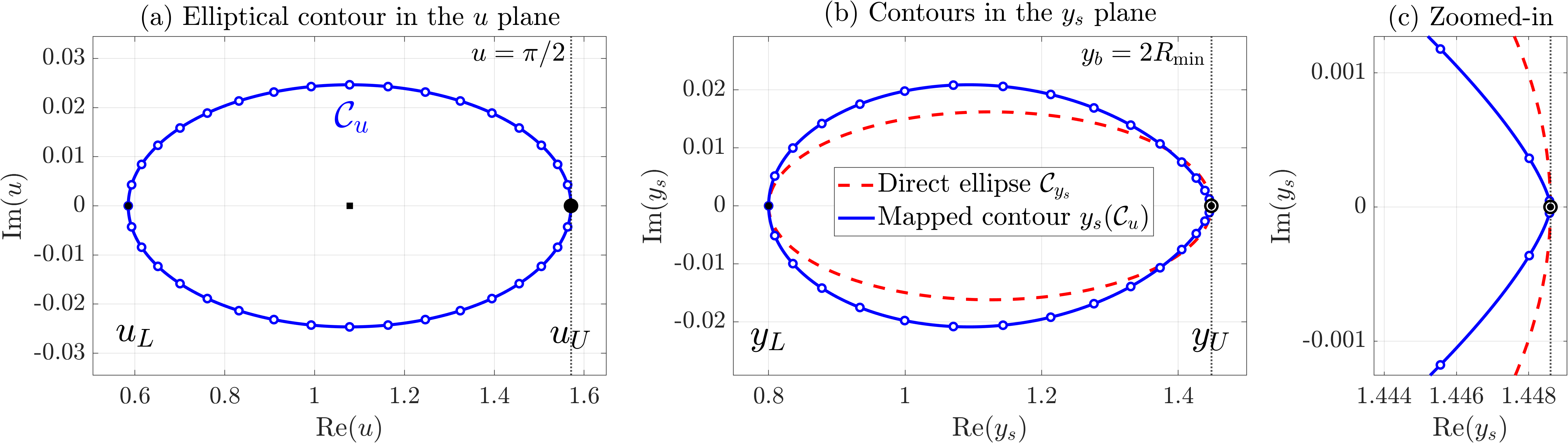}
    \caption{Elliptical contour in the $u$ plane (left), its mapped contour and the directly constructed elliptical contour in the $y_s$ plane (middle), and a zoomed-in view near the branch point (right).}
    \label{fig:contour}
\end{figure*}

An elliptical contour $\mathcal{C}_u$ is constructed in the complex-$u$ plane:
\begin{equation}
\begin{aligned}
    z_u(\xi) &= c_u+a_u\cos(2\pi\xi) +\mathrm{i}b_u\sin(2\pi\xi),\\
    \frac{dz_u}{d\xi} &= -2\pi a_u\sin(2\pi\xi)+\mathrm{i}2\pi b_u\cos(2\pi\xi),
\end{aligned}
\label{eq:u_contour}
\end{equation}
where
\begin{equation}
    c_u=\frac{u_U+u_L}{2}, \qquad a_u=\frac{u_U-u_L}{2}, \qquad b_u=\beta a_u.
    \label{eq:u_contour_parameters}
\end{equation}
Fig.~\ref{fig:contour} illustrates an example of the contour transformation and its behavior near the branch point. In this example, $y_{\min}=0.8$ AU, $y_{\max}=2.0$ AU, $2R_{\min}=1.4486$ AU, and $\beta_u=0.05$ are used. The left panel shows an elliptical contour in the complex-$u$ plane, whose lower and upper bounds correspond to the mapped interval $[u_L,u_U]$. The blue circles indicate uniformly distributed contour nodes in the $u$ plane. In the $y_s$ plane, the mapped image of this contour is shown by the blue curve in the middle panel, whereas the red dashed curve represents an ellipse constructed directly using the variable $y_s$. The uniformly distributed nodes in the $u$ plane are also mapped into the $y_s$ plane and become denser near the branch point. The right panel provides a zoomed-in view near the branch point, showing that the mapped contour moves away from the branch point more rapidly than the directly constructed $y_s$ ellipse. This behavior suggests that the transformed formulation may be less sensitive to the branch-point singularity and therefore potentially more numerically robust.

The number of enclosed roots is evaluated directly in the transformed plane:
\begin{equation}
    N_{\ell}^{(u)} = \operatorname{round}
    \left[ \operatorname{Re} \left(\frac{1}{2\pi\mathrm{i}}\oint_{\mathcal{C}_u}
    \frac{g_{\ell}'(z_u)}{g_{\ell}(z_u)}\,dz_u\right) \right].
\label{eq:u_argument_principle}
\end{equation}
To recover the candidate distances $y_s$ directly, the Cauchy moments are constructed using the transformation in Eq.~\eqref{eq:u_transformation}:
\begin{equation}
    I_p^{(u)} = \oint_{\mathcal{C}_u}
    \frac{\left[2R_{\min}\sin z_u\right]^p}{g_{\ell}(z_u)}\left(2R_{\min}\cos z_u\right)\,dz_u.
\label{eq:u_cauchy_moments}
\end{equation}
Although evaluated along $\mathcal C_u$, these are moments of $y_s$ because the numerator contains $y_s^p$ and the factor $2R_{\min}\cos z_u$ corresponds to $dy_s/dz_u$. Consequently, Eqs.~\eqref{eq:single_root_recovery}--\eqref{eq:two_root_recovery} recover the distance $y_s$ directly, without first recovering the roots in $u$ and mapping them through $y_s=2R_{\min}\sin u$.

All candidate distances are then paired with their corresponding sign combinations and validated using Eq.~\eqref{eq:D}. The transformation therefore changes only the numerical representation of the scalar root-recovery problem. It does not modify the geometry feasibility test, the set of feasible roots within the search interval, or the subsequent trilateration procedure. The resulting algorithm remains free of a pointwise initial guess and requires only a specified search interval.

\subsection{Geometry-Dependent Sensitivity}

While the transformation in Eq.~\eqref{eq:u_transformation} regularizes the singular behavior of the derivative associated with the branch point, it does not eliminate the inherent sensitivity of the observation geometry. For a simple root $u^\ast$ satisfying
\begin{equation}
    g(u^\ast,\mathbf{m})=0,
\end{equation}
where $\mathbf{m}$ denotes the LOS measurements and other geometry-dependent quantities, a first-order perturbation is expressed as
\begin{equation}
    \delta u \approx - \frac{\nabla_{\mathbf{m}}g(u^\ast,\mathbf{m})\cdot\delta\mathbf{m}}
                            { \partial g(u^\ast,\mathbf{m})/\partial u}.
    \label{eq:root_measurement_sensitivity}
\end{equation}
Therefore, a small value of $|\partial g/\partial u|$ may amplify measurement perturbations and indicate locally ill-conditioned geometry.

The derivative magnitude alone, however, is not a complete error or observability metric because the resulting sensitivity also depends on the measurement gradient and the overall observation geometry. Accordingly, the transformation to the complex-$u$ plane mitigates the branch-point-induced numerical instability but does not eliminate all geometry-dependent sensitivity.

\section{Candidate Selection and Initial Orbit Determination}
\label{sec:5Candidate_IOD}

At each measurement epoch, the proposed contour-integral procedure in the complex-$u$ plane returns the scalar roots within the given distance interval that satisfy the geometric-consistency condition in Eq.~\eqref{eq:D}. The resulting scalar candidate set is written as
\begin{equation}
    \mathcal{Y}_k = \left\{ \left( y_{s,k}^{(q)},\mathbf{s}_{k}^{(q)}\right)\right\}_{q=1}^{n_{y,k}},
    \label{eq:scalar_candidate_set}
\end{equation}
where $k$ denotes the measurement-epoch index, $n_{y,k}$ is the number of feasible scalar candidates recovered at epoch $k$, and $q=1,\ldots,n_{y,k}$ indexes these candidates. Let the vector
\begin{equation}
    \mathbf{s}_{k}^{(q)} = \left[ s_{\phi_1},s_{\phi_2},s_{\gamma_1},s_{\gamma_2}\right]_{k}^{(q)}
\end{equation}
denote the sign combination associated with the $q$th candidate at epoch $k$. When the same scalar distance is obtained from multiple sign combinations, only one value of distance $y_s$ and one corresponding sign combination are retained.

The inertial position can be reconstructed based on the procedure presented in previous studies~\cite{negrete2024geometric, choi2026ambiguity}. The distances $y_1$ and $y_2$ are first evaluated using Eq.~\eqref{eq:y1y2} for a given pair $\left(y_{s,k}^{(q)},\mathbf{s}_{k}^{(q)}\right)$. An orthonormal basis for the base frame is then defined as
\begin{equation}
\begin{aligned}
    \hat{\mathbf{e}}_1 &= \frac{\mathbf{r}_1}{r_1},\\
    \hat{\mathbf{e}}_2 &= \frac{ \mathbf{r}_2 - \left(\mathbf{r}_2\cdot\hat{\mathbf{e}}_1\right)\hat{\mathbf{e}}_1}
    {\left\|\mathbf{r}_2-\left(\mathbf{r}_2\cdot\hat{\mathbf{e}}_1\right)\hat{\mathbf{e}}_1\right\|},\\
    \hat{\mathbf{e}}_3 &= \hat{\mathbf{e}}_1\times\hat{\mathbf{e}}_2.
\end{aligned}
\label{eq:trilateration_basis}
\end{equation}
The corresponding rotation matrix from the base frame to the inertial frame is
\begin{equation}
    \mathbf{T} =
    \begin{bmatrix}
        \hat{\mathbf{e}}_1 &
        \hat{\mathbf{e}}_2 &
        \hat{\mathbf{e}}_3
    \end{bmatrix}.
    \label{eq:trilateration_transformation}
\end{equation}
The spacecraft coordinates in this basis, denoted by $\bar{x}$, $\bar{y}$, and $\bar{z}^{(\pm)}$, are obtained from 
\begin{equation}
\begin{aligned}
    \bar{x} &= \frac{y_s^2-y_1^2+r_1^2}{2r_1},\\
    \bar{y} &= \frac{y_s^2-y_2^2+r_2^2-2\left(\mathbf{r}_2\cdot\hat{\mathbf{e}}_1\right)\bar{x}}
                    {2\mathbf{r}_2\cdot\hat{\mathbf{e}}_2},\\
    \bar{z}^{(\pm)} &= \pm \sqrt{y_s^2-\bar{x}^2-\bar{y}^2}.
\end{aligned}
\label{eq:trilateration_coordinates}
\end{equation}
The two mirror-position candidates in the inertial frame with respect to the Sun are obtained through the rotation
\begin{equation}
    \mathbf{r}_{\mathrm{SC/S}}^{(\pm)} = \mathbf{T}
    \begin{bmatrix}
        \bar{x}\\
        \bar{y}\\
        \bar{z}^{(\pm)}
    \end{bmatrix}.
    \label{eq:mirror_position_candidates}
\end{equation}
Consequently, each scalar root and its associated sign combination generally generate two mirror inertial-position candidates located above and below the $P_0$--$P_1$--$P_2$ plane~\cite{fang1986trilateration,negrete2024geometric,choi2026ambiguity}. Since the number of scalar roots and feasible inertial positions via trilateration can vary among measurement epochs, the candidate sets are maintained independently at each epoch.

\subsection{Wahba's Problem and Singular Value Decomposition}

Although previous studies recovered the spacecraft attitude associated with each position candidate, the mirror ambiguity arising through trilateration remained unresolved~\cite{negrete2024geometric,choi2026ambiguity}. This study addresses this remaining ambiguity by evaluating each position candidate based on the consistency between the three measured body-frame LOS vectors and the corresponding inertial LOS vectors. This comparison is performed using a Wahba-based consistency test~\cite{wahba1965least-squares} applied independently to every position candidate. This consistency test can substantially reduce the number of candidates while not always uniquely determining the inertial position.

Let $n_{r,k}$ denote the number of feasible inertial-position candidates reconstructed through trilateration from the distance candidates in the set $\mathcal{Y}_k$ at measurement epoch $k$. When $\bar{z}\neq0$, each distance produces two inertial-position candidates, resulting in $n_{r,k}=2n_{y,k}$. Whereas the previously defined index $q$ identifies the scalar candidates in $\mathcal{Y}_k$, $c=1,\ldots,n_{r,k}$ indexes the position candidates. For the $c$th position candidate at measurement epoch $k$, the inertial-frame LOS vector from the spacecraft to body $P_j$ is given by
\begin{equation}
    \hat{\boldsymbol{\rho}}_{I,j,k}^{(c)} =
    \frac{\mathbf{r}_{j,k}-\mathbf{r}_{\mathrm{SC},k}^{(c)}}
         {\left\|\mathbf{r}_{j,k}-\mathbf{r}_{\mathrm{SC},k}^{(c)}\right\|},
    \qquad j\in\{0,1,2\}.
    \label{eq:candidate_inertial_los}
\end{equation}
Let $\hat{\boldsymbol{\rho}}_{B,j,k}$ denote the corresponding LOS vector measured in the body frame. At measurement epoch $k$, let $\mathbf{C}_{I\rightarrow B,k}^{(c)}$ denote the rotation matrix from the inertial frame to the body frame for the $c$th candidate. The nonnegative weight $w_j$ represents the relative confidence assigned to the $j$th LOS measurement. The attitude associated with each position candidate is obtained by solving Wahba's problem~\cite{wahba1965least-squares}:
\begin{equation}
    \underset{\mathbf{C}_{I\rightarrow B,k}^{(c)}\in\mathrm{SO}(3)}{\operatorname{minimize}} \quad
    J_k^{(c)} = \sum_{j=0}^{2} w_j \left\| \hat{\boldsymbol{\rho}}_{B,j,k} -
    \mathbf{C}_{I\rightarrow B,k}^{(c)} \hat{\boldsymbol{\rho}}_{I,j,k}^{(c)} \right\|^2.
    \label{eq:wahba_cost}
\end{equation}

The attitude profile matrix is defined as~\cite{shuster2006generalized}
\begin{equation}
    \mathbf{H}_k^{(c)} = \sum_{j=0}^{2} w_j \hat{\boldsymbol{\rho}}_{B,j,k} 
    \left(\hat{\boldsymbol{\rho}}_{I,j,k}^{(c)}\right)^{T}.
    \label{eq:wahba_cross_covariance}
\end{equation}
Using the SVD solution of Wahba's problem~\cite{markley1988svd}, this matrix is decomposed as
\begin{equation}
    \mathbf{H}_k^{(c)} = \mathbf{U}_k^{(c)} \boldsymbol{\Sigma}_k^{(c)} \left(\mathbf{V}_k^{(c)}\right)^{T}.
    \label{eq:wahba_svd}
\end{equation}
The optimal proper rotation is then
\begin{equation}
    \mathbf{C}_{I\rightarrow B,k}^{(c)} = \mathbf{U}_k^{(c)} \mathbf{M}_k^{(c)} \left(\mathbf{V}_k^{(c)}\right)^{T},
    \label{eq:wahba_attitude}
\end{equation}
where
\begin{equation}
    \mathbf{M}_k^{(c)} = \operatorname{diag}
    \left[1,\,1,\,\det\left(\mathbf{U}_k^{(c)}\left(\mathbf{V}_k^{(c)}\right)^{T}\right)\right].
    \label{eq:wahba_proper_rotation}
\end{equation}
The determinant correction restricts the estimated attitude to $\mathrm{SO}(3)$ and prevents an improper orthogonal transformation from being interpreted as a spacecraft attitude. However, this correction alone does not always eliminate one of the two mirror-position candidates produced by trilateration. A position candidate is rejected only when its minimized LOS residual in Eq.~\eqref{eq:wahba_cost} exceeds a given tolerance.

Position candidates satisfying $J_k^{(c)}\leq\varepsilon_J$ are retained. The resulting feasible single-epoch candidate set is
\begin{equation}
    \mathcal{A}_k = \left\{\left(\mathbf{r}_{\mathrm{SC},k}^{(c)},
    \mathbf{C}_{I\rightarrow B,k}^{(c)},y_{s,k}^{(c)},\mathbf{s}_k^{(c)}\right)
    :J_k^{(c)}\leq\varepsilon_J\right\}_{c=1}^{n_{r,k}},
    \label{eq:admissible_epoch_set}
\end{equation}
While the Wahba-based consistency test does not guarantee a unique inertial-position solution after trilateration, it substantially reduces the number of candidates in many cases. To clarify this limitation, define the following matrices from the LOS vectors:
\begin{equation}
    \mathbf{A}_{B,k} =
    \begin{bmatrix}
        \hat{\boldsymbol{\rho}}_{B,0,k}^{T}\\
        \hat{\boldsymbol{\rho}}_{B,1,k}^{T}\\
        \hat{\boldsymbol{\rho}}_{B,2,k}^{T}
    \end{bmatrix},
    \qquad
    \mathbf{A}_{I,k}^{(c)} =
    \begin{bmatrix}
        \left(\hat{\boldsymbol{\rho}}_{I,0,k}^{(c)}\right)^{T}\\
        \left(\hat{\boldsymbol{\rho}}_{I,1,k}^{(c)}\right)^{T}\\
        \left(\hat{\boldsymbol{\rho}}_{I,2,k}^{(c)}\right)^{T}
    \end{bmatrix}.
    \label{eq:stacked_los_matrices}
\end{equation}
If a candidate exactly reproduces the three measurements through a proper rotation, then
\begin{equation}
    \mathbf{A}_{B,k} = \mathbf{A}_{I,k}^{(c)} \left(\mathbf{C}_{I\rightarrow B,k}^{(c)}\right)^{T},
\end{equation}
and consequently
\begin{equation}
    \mathbf{A}_{B,k}\mathbf{A}_{B,k}^{T}
    =
    \mathbf{A}_{I,k}^{(c)}
    \left(\mathbf{A}_{I,k}^{(c)}\right)^{T}.
    \label{eq:los_gram_consistency}
\end{equation}

Eqs~\eqref{eq:wahba_cost} and~\eqref{eq:los_gram_consistency} show that the Wahba residual tests the mutual angular geometry of the three LOS vectors. More than one geometrically distinct position candidate may produce the same LOS Gram matrix and, when related to the measured LOS configuration through a proper rotation, yield $J_k^{(c)}\approx0$. In that case, all measurement-consistent candidates are retained rather than selecting the candidate with the smallest residual solely because of negligible numerical differences among the residual values.

Accordingly, scalar-root recovery, inertial-position reconstruction, and reduction of the position-candidate ambiguity arising from trilateration are three distinct outcomes. A successful contour-integral solution does not necessarily imply that $|\mathcal{A}_k|=1$; resolving any remaining ambiguity requires additional information, such as multi-epoch data or independent LOS measurements at the same epoch.

\subsection{Multi-Epoch Ambiguity Resolution}

Define $n_k=|\mathcal{A}_k|$ as the number of feasible position-attitude candidates at epoch $t_k$. If $n_1=n_2=1$, the two positions are uniquely selected, and the initial orbit is determined directly by solving Lambert's problem. If either value is greater than one, additional information is required. For these cases, this study proposes two approaches: an attitude-based method requiring two measurement epochs and a position-based method requiring three measurement epochs.

\subsubsection{Attitude-Based Method}

The attitude-based method, denoted by \texttt{ATT}, assumes that the spacecraft attitude variation over the measurement interval is sufficiently small. For every candidate-index pair, $(c_1,c_2)\in\{1,\ldots,n_1\}\times\{1,\ldots,n_2\}$, the relative rotation from the body frame at the first epoch to that at the second epoch is
\begin{equation}
    \mathbf{C}_{\mathrm{rel}}^{(c_1,c_2)} = \mathbf{C}_{I\rightarrow B,2}^{(c_2)} \left( \mathbf{C}_{I\rightarrow B,1}^{(c_1)}\right)^{T}.
    \label{eq:relative_attitude}
\end{equation}
Its principal rotation angle is
\begin{equation}
    \Phi_{c_1,c_2} = \cos^{-1} \left[ 
    \frac{\operatorname{tr}\left(\mathbf{C}_{\mathrm{rel}}^{(c_1,c_2)}\right)-1}{2}
    \right].
    \label{eq:principal_attitude_change}
\end{equation}

Among the remaining candidate pairs, the one that minimizes the spacecraft rotational angle is selected as
\begin{equation}
    \left(c_1^{\ast},c_2^{\ast}\right) = \underset{(c_1,c_2)}{\arg\min} \; \Phi_{c_1,c_2},
    \label{eq:att_selection}
\end{equation}
in agreement with the small-attitude-variation assumption. The corresponding positions and attitudes are selected from $\mathcal{A}_1$ and $\mathcal{A}_2$.

The \texttt{ATT} method requires only two measurement epochs. It is particularly useful when the measurement interval is short enough for the small-attitude-variation assumption to remain valid. However, the method may become unreliable if the spacecraft is tumbling, undergoing an attitude maneuver, or observed over an excessively long measurement interval.

\subsubsection{Position-Based Method}

The position-based method, denoted by \texttt{POS}, evaluates candidate sequences based on their dynamical consistency under two-body motion. Consequently, it requires three measurement epochs but does not rely on the small-attitude-variation assumption.

For every candidate position pair at the first two epochs, Lambert's problem is solved:
\begin{equation}
\begin{aligned}
    \left(\mathbf{v}_{\mathrm{SC},1}^{(c_1,c_2)},\mathbf{v}_{\mathrm{SC},2}^{(c_1,c_2)}\right) =
    \mathcal{L} \left(\mathbf{r}_{\mathrm{SC},1}^{(c_1)},\mathbf{r}_{\mathrm{SC},2}^{(c_2)},\Delta t_{12}\right),
\end{aligned}
\label{eq:pos_lambert_solution}
\end{equation}
where $\Delta t_{12}=t_2-t_1$ is the time interval between the two measurement epochs, and
$\mathbf{v}_{\mathrm{SC},1}^{(c_1,c_2)}$ and $\mathbf{v}_{\mathrm{SC},2}^{(c_1,c_2)}$ are the corresponding spacecraft velocities at these epochs, respectively. The operator $\mathcal{L}$ denotes the Lambert solver.

The state corresponding to the candidate pair $(c_1,c_2)$ is subsequently propagated from the second epoch to the third epoch:
\begin{equation}
    \widehat{\mathbf{r}}_{\mathrm{SC},3}^{(c_1,c_2)} = \mathcal{K}
    \left( \mathbf{r}_{\mathrm{SC},2}^{(c_2)}, \mathbf{v}_{\mathrm{SC},2}^{(c_1,c_2)}, \Delta t_{23} \right),
    \label{eq:pos_kepler_propagation}
\end{equation}
where $\Delta t_{23}=t_3-t_2$ is the time interval between the second and third measurement epochs, and $\mathcal{K}$ denotes two-body Keplerian propagation. The predicted position is then compared with every feasible position candidate at the third epoch:
\begin{equation}
    J_{\mathrm{POS}}^{(c_1,c_2,c_3)} = \left\| \widehat{\mathbf{r}}_{\mathrm{SC},3}^{(c_1,c_2)} -
    \mathbf{r}_{\mathrm{SC},3}^{(c_3)} \right\|_2.
    \label{eq:pos_consistency_cost}
\end{equation}
The selected sequence minimizes the deviation between the two-body-propagated position and the reconstructed position:
\begin{equation}
    \left(c_1^{\ast},c_2^{\ast},c_3^{\ast}\right) = \underset{c_1, c_2, c_3}{\arg\min}\;
    J_{\mathrm{POS}}^{(c_1, c_2, c_3)}.
    \label{eq:pos_selection}
\end{equation}

Although the attitude information is not needed, the \texttt{POS} method requires an additional measurement at a third epoch. The method also incurs a higher computational load, which does not necessarily preclude onboard implementation. In addition, the performance of the \texttt{POS} method depends on the measurement intervals. If either $\Delta t_{12}$ or $\Delta t_{23}$ is too short, the candidate orbits may not separate sufficiently to be distinguished reliably, potentially resulting in incorrect candidate selection.

\subsection{Complete Initial Orbit Determination Procedure}

The complete procedure for angles-only IOD is summarized in Algorithm~\ref{alg:complete_iod}. The proposed \texttt{ATT} and \texttt{POS} methods accommodate different numbers of position candidates at each epoch. When multiple solutions remain after the single-epoch consistency test, a consistent sequence is selected using either the \texttt{ATT} or \texttt{POS} method. In the simulations, the proposed IOD algorithm uses neither simulation truth nor prior knowledge of the orbit, distance, or attitude and does not require a pointwise initial guess for root finding. Simulation truth is used only in postprocessing to identify the reference-matching candidate and to compute its error.

\begin{algorithm}[htbp]
\caption{Complete Angles-Only Initial Orbit Determination Procedure}
\label{alg:complete_iod}
\begin{algorithmic}[1]

\Require Body ephemerides $\mathbf{r}_{j,k}$, body-frame LOS measurements
$\hat{\boldsymbol{\rho}}_{B,j,k}$, specified search bounds $[y_{\min},y_{\max}]$, contour parameters $N$, tolerances $\varepsilon_D$ and $\varepsilon_J$, and selection method $\mathcal{M}\in\{\texttt{ATT},\texttt{POS}\}$

\Ensure Recovered spacecraft states $\mathbf{x}_1$ and $\mathbf{x}_2$

\For{each measurement epoch $k$}
    \State Compute $R_1$, $R_2$, and $R_{\min}$
    \State Determine the effective bounds $[y_L,y_U]$ using Eq.~\eqref{eq:u_endpoint_margin} and map them to $[u_L,u_U]$ using Eq.~\eqref{eq:u_bounds}
    \State Initialize the scalar candidate set $\mathcal{Y}_k \gets \emptyset$

    \For{each sign combination $\ell = 1,\ldots,9$}
        \State Construct the contour $\mathcal{C}_u$
        \State Evaluate the root count $N_{\ell}^{(u)}$ using Eq.~\eqref{eq:u_argument_principle}

        \If{$N_{\ell}^{(u)}=1$}
            \State Evaluate $I_0^{(u)}$ and $I_1^{(u)}$ using Eq.~\eqref{eq:u_cauchy_moments}
            \State Recover one candidate using $y_s=I_1^{(u)}/I_0^{(u)}$

        \ElsIf{$N_{\ell}^{(u)}=2$}
            \State Evaluate $I_p^{(u)}$, $p=0,1,2,3$ using Eq.~\eqref{eq:u_cauchy_moments}
            \State Compute $S$ and $P$ using Eq.~\eqref{eq:two_root_coefficients}
            \State Recover two candidates using Eq.~\eqref{eq:two_root_recovery}
        \EndIf

        \For{each recovered $y_s$}
            \If{$|D(y_s)|<\varepsilon_D$}
                \State Add $(y_s,\mathbf{s}_{\ell})$ to $\mathcal{Y}_k$
            \EndIf
        \EndFor
    \EndFor

    \State Initialize the feasible candidate set $\mathcal{A}_k \gets \emptyset$
    
    \For{each $(y_s,\mathbf{s}) \in \mathcal{Y}_k$}
        \State Compute $y_1$ and $y_2$ using Eq.~\eqref{eq:y1y2}
        \State Generate the trilateration mirror-position candidates

        \For{each real position candidate $\mathbf{r}_{\mathrm{SC},k}^{(c)}$}
            \State Solve Wahba's problem using the three LOS measurements
            \State Compute $\mathbf{C}_{I\rightarrow B,k}^{(c)}$ and $J_k^{(c)}$ using
            Eqs.~\eqref{eq:wahba_attitude} and \eqref{eq:wahba_cost}
            
            \If{$J_k^{(c)} \leq \varepsilon_J$}
                \State Add the position, attitude, distance, and sign combination to $\mathcal{A}_k$
            \EndIf
        \EndFor
    \EndFor
\EndFor

\If{$|\mathcal{A}_1| = |\mathcal{A}_2| = 1$}
    \State Select the candidate at each of the first two epochs

\ElsIf{$\mathcal{M} = \texttt{ATT}$}
    \State Select $(c_1^\ast,c_2^\ast)$ using Eq.~\eqref{eq:att_selection}

\ElsIf{$\mathcal{M} = \texttt{POS}$}
    \State Select $(c_1^\ast,c_2^\ast,c_3^\ast)$ using Eq.~\eqref{eq:pos_selection}
\EndIf

\State Solve Lambert's problem between the selected epoch-1 and epoch-2 positions

\State Recover $\mathbf{v}_{\mathrm{SC},1}$ and $\mathbf{v}_{\mathrm{SC},2}$
\State Construct
        $\mathbf{x}_k =
        \begin{bmatrix}
            \mathbf{r}_{\mathrm{SC},k}^{T} &
            \mathbf{v}_{\mathrm{SC},k}^{T}
        \end{bmatrix}^{T}$,
        $k \in \{1,2\}$
\end{algorithmic}
\end{algorithm}

\section{Numerical Results}
\label{sec:6results}

The proposed framework is evaluated using an Earth--Mars mission departing from Earth on November 23, 2028, and arriving at Mars on September 19, 2029~\cite{choi2025multidisciplinary}. The spacecraft trajectory is propagated in a heliocentric coordinate system, and the numerical analysis is performed for times of flight (TOFs) ranging from 10 to 290 days within the approximately 300-day transfer. Position and velocity are expressed in AU and AU/TU, respectively. Here, AU denotes the astronomical unit, and TU is the canonical time unit that sets the Sun's gravitational parameter to unity.

The specified distance interval for root recovery is $y_s\in[0.8,2.0]\ \mathrm{AU}$. Because the orbital radii of Earth and Mars are approximately 1.0 and 1.52 AU, respectively, this interval sufficiently covers the expected heliocentric-distance range of the transfer trajectory. The upper bound of 2.0 AU may be further restricted by the branch point $y_b=2R_{\min}$. The contours in Eqs.~\eqref{eq:ys_contour} and~\eqref{eq:u_contour} are uniformly discretized using $N=250$ nodes, unless otherwise specified. The aspect ratios in Eqs.~\eqref{eq:ys_contour_parameters} and~\eqref{eq:u_contour_parameters} are set to $\beta_y=\beta_u=0.05$. Candidate distance roots are retained when the geometric-consistency residual satisfies $|D(y_s)|<10^{-3}$. The LOS measurement weights are identical, with $w_j=1$ for all $j$, and the tolerance for the minimized Wahba cost in Eq.~\eqref{eq:wahba_cost} is set to $\varepsilon_J=10^{-10}$.

For the stochastic analyses, independent uniform half-pixel errors are applied to the right ascension and declination measurements of the two planetary LOS vectors~\cite{choi2026ambiguity,choi2026deep-space}. The measurement-error model is
\begin{equation}
\begin{aligned}
    \Delta\alpha &\sim \mathcal{U}\!\left(-0.00423^\circ,\,0.00423^\circ\right),\\
    \Delta\delta &\sim \mathcal{U}\!\left(-0.00424^\circ,\,0.00424^\circ\right).
\end{aligned}
\label{eq:angular_measurement_errors}
\end{equation}
where $\mathcal{U}(a,b)$ denotes the continuous uniform distribution over the interval $[a,b]$. Thus, their standard deviations are $0.00244^\circ$ and $0.00245^\circ$, respectively. The Sun LOS is assumed to be error-free and is retained as the reference direction, consistent with the measurement configuration considered in the previous studies~\cite{choi2026ambiguity, choi2026deep-space}. If required, Sun-measurement uncertainty can be incorporated by applying an appropriate angular-error model to the Sun LOS in the same manner.

\subsection{Deterministic Scalar-Root Comparison}

First, a deterministic analysis is performed to compare the root-recovery performance of the direct-$y_s$ and transformed-$u$ contour formulations. For the direct-$y_s$ formulation, the number of contour nodes is set to $N=1000$, and the upper-bound margin in Eq.~\eqref{eq:direct_margin} is set to $\varepsilon_b=10^{-5}$. For the transformed-$u$ formulation, $N=250$ is used as specified previously, and $\varepsilon$ in Eq.~\eqref{eq:u_endpoint_margin} is selected near the machine precision. This analysis also examines whether increasing the number of contour nodes can overcome the limitation of the direct formulation when a root lies near the branch point.

\begin{figure}[hbtp]
    \centering
    \includegraphics[width=3.25in]{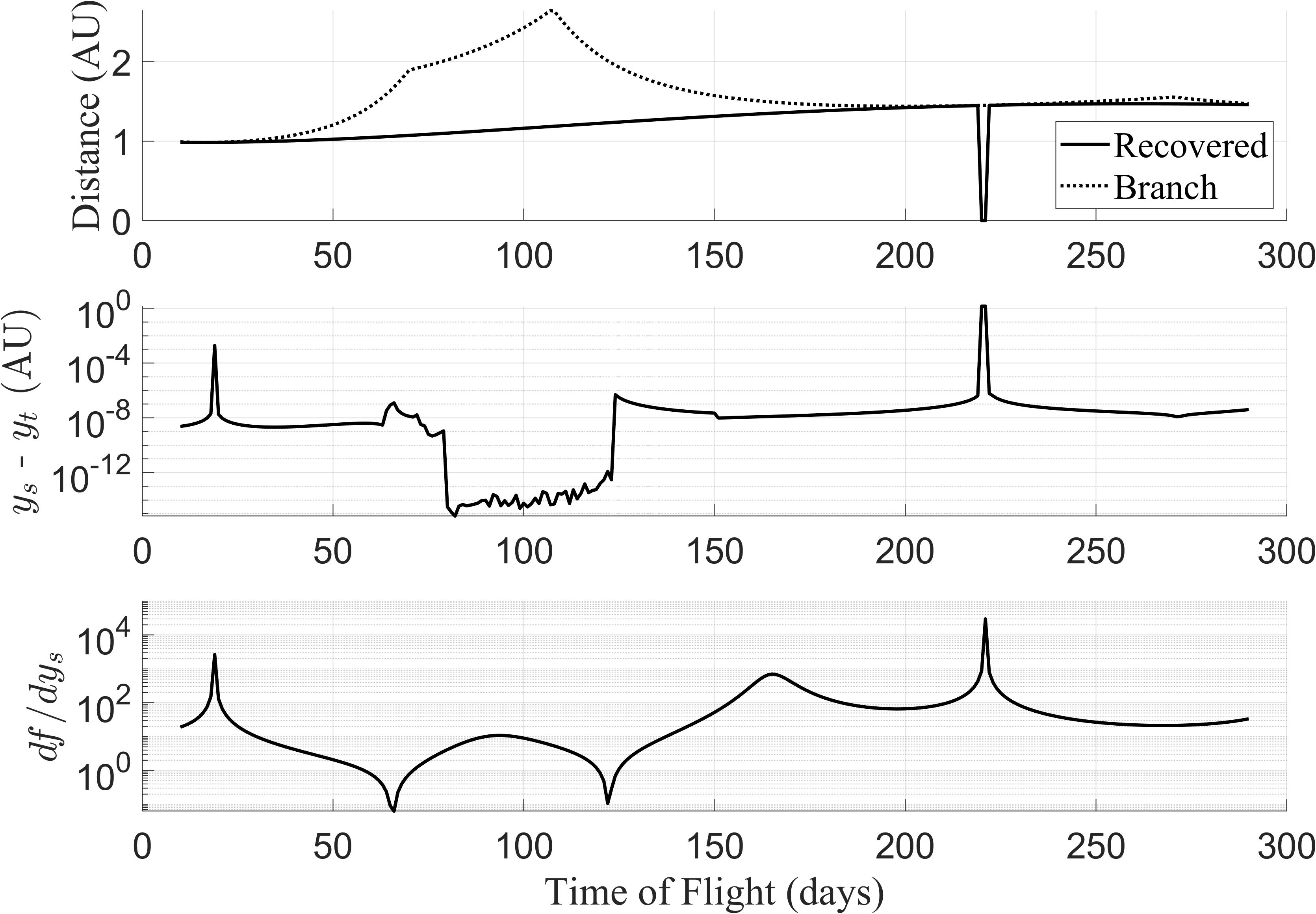}
    \caption{Deterministic scalar-root recovery using the direct-$y_s$ contour-integral formulation: branch-point and recovered distance (top), absolute distance error (middle), and first-derivative magnitude $\left|df/dy_s\right|$ (bottom).}
    \label{fig:det_scalar_ys}
\end{figure}

Fig.~\ref{fig:det_scalar_ys} shows the deterministic root recovery of the direct-$y_s$ contour integration. The top panel shows the branch point (dotted), $y_b=2R_{\min}$, and the recovered distance (solid) at each time of flight. The distance $y_s$ approaches the branch point near TOFs of 19 and 221 days, although the branch point remains above the solution throughout the entire TOF range. Near a TOF of 221 days, $y_s$ is not correctly recovered. The middle panel shows the absolute error on a logarithmic scale. The error increases sharply near TOFs of 19 and 221 days, where $y_s$ approaches the branch point. This result demonstrates that root recovery using direct-$y_s$ contour integration becomes numerically unstable near the branch point. The bottom panel shows the magnitude of the first derivative, $\left|df/dy_s\right|$, which increases rapidly near the same TOFs. This rapid derivative growth is consistent with $y_s$ approaching the branch point and indicates branch-point-induced numerical sensitivity.

\begin{figure}[hbtp]
    \centering
    \includegraphics[width=3.25in]{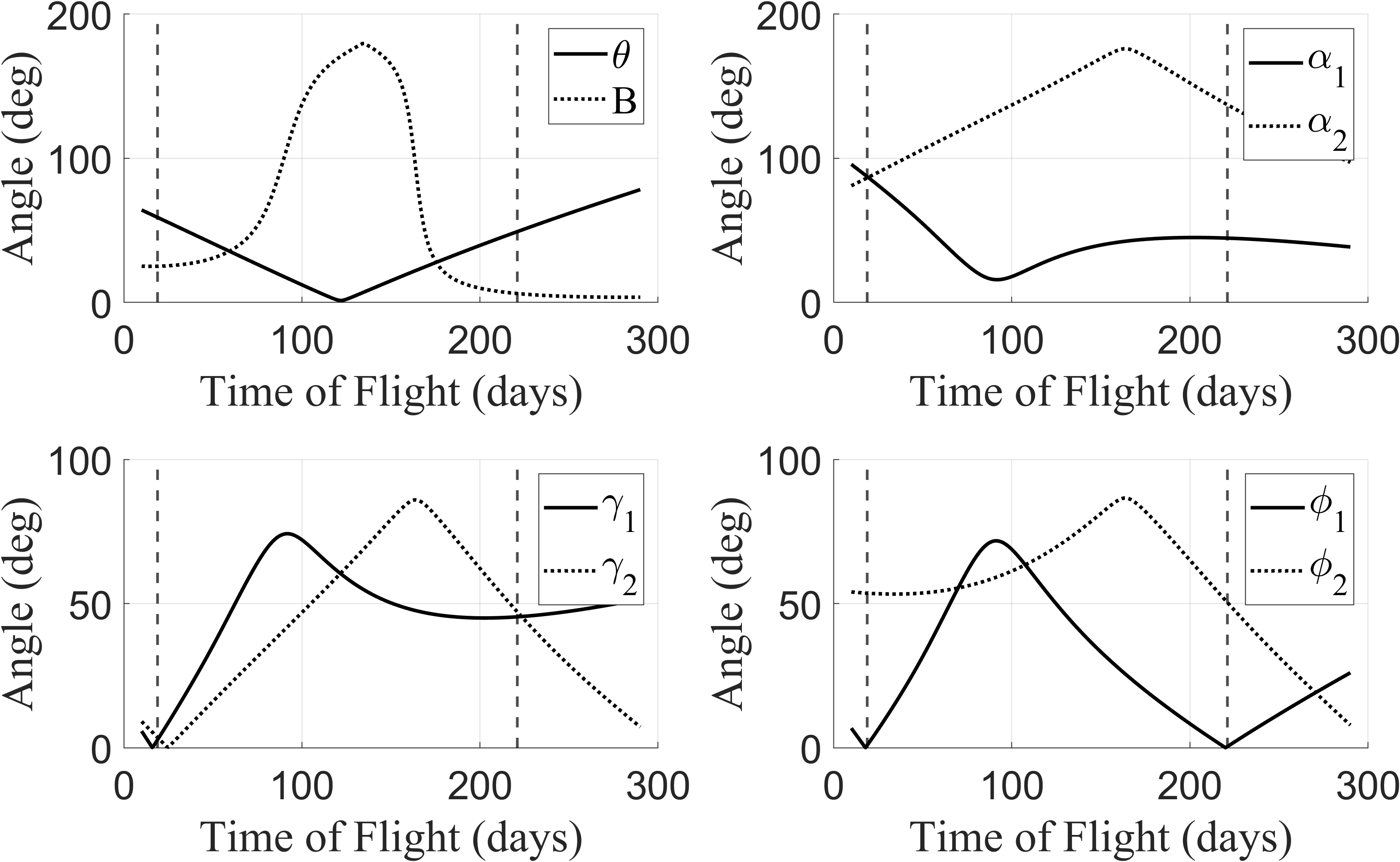}
    \caption{Variation of the geometric and observation angles with time of flight: $\theta$ and $B$ (top left), $\gamma_i$ (bottom left), $\alpha_i$ (top right), and $\phi_i$ (bottom right).}
    \label{fig:various_angles}
\end{figure}

Fig.~\ref{fig:various_angles} illustrates the variation of each angle over the entire TOF range to further investigate the relationship between the observation geometry and the proximity of the solution to the branch point. The panels show $\theta$ and $B$ (top left), $\gamma_i$ (bottom left), $\alpha_i$ (top right), and $\phi_i$ (bottom right). TOFs of 19 and 221 days are marked by dashed vertical lines. At these epochs, $\phi_1$ tends to zero as $y_s$ approaches the branch point. In these regions, $\sqrt{4R_1^2-y_s^2}\rightarrow0$, and Eq.~\eqref{eq:phi_relations} therefore gives $\phi_1\rightarrow0$. The near-zero first-derivative magnitude near a TOF of 122 days may result from the near-collinearity of the three celestial bodies because the angle $\theta$ becomes small at this point. However, the angular profiles alone do not sufficiently explain the other near-zero derivative observed near a TOF of 66 days.

\begin{figure}[hbtp]
    \centering
    \includegraphics[width=3.25in]{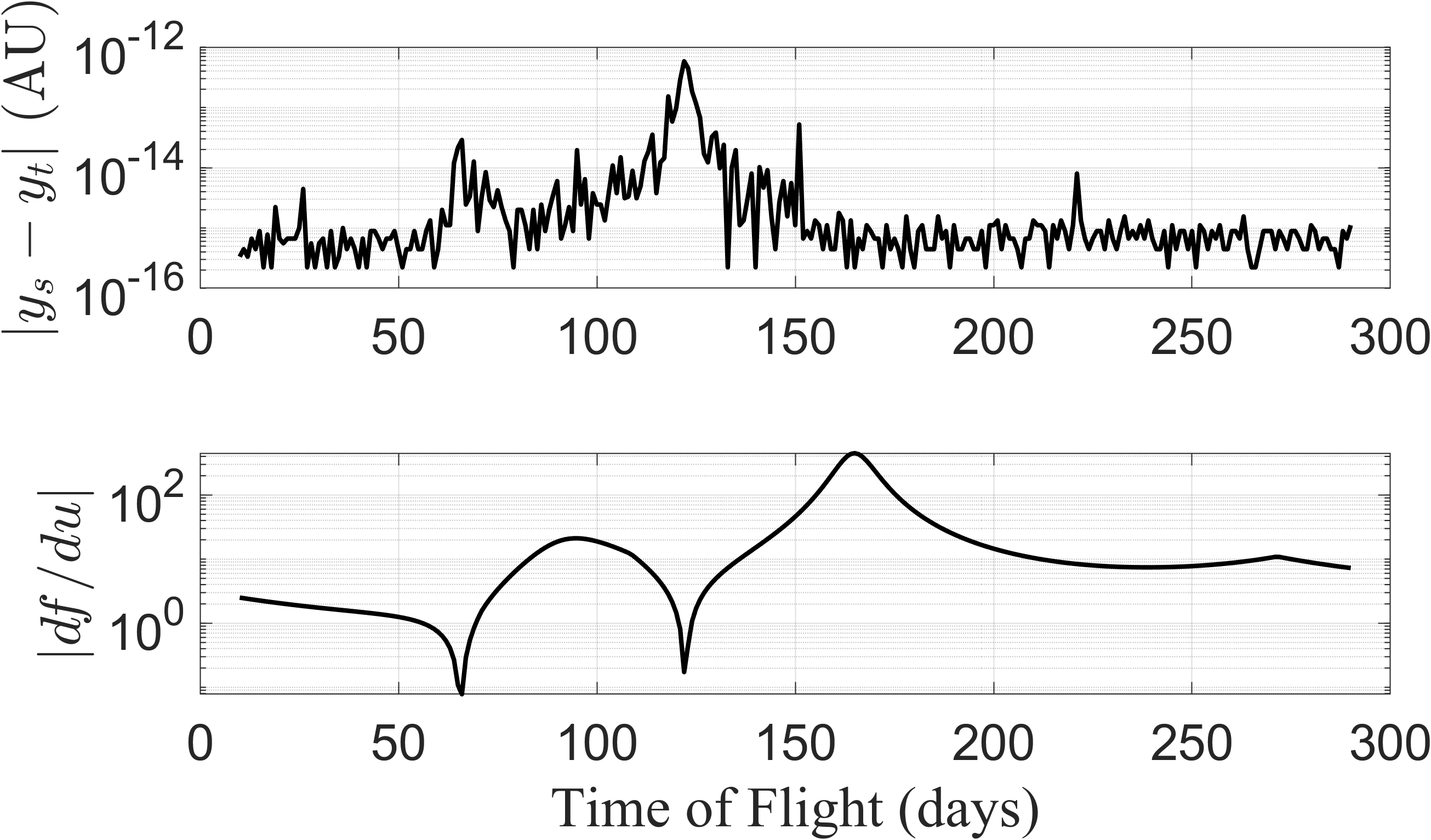}
    \caption{Deterministic root recovery using the transformed-$u$ contour-integral formulation: absolute distance error (top) and transformed first-derivative magnitude $\left|dg/du\right|$ (bottom).}
    \label{fig:det_scalar_uu}
\end{figure}

After applying the transformation in Eq.~\eqref{eq:u_transformation}, the corresponding results are shown in Fig.~\ref{fig:det_scalar_uu}. The top panel presents the absolute error of the recovered distance, and the bottom panel illustrates the magnitude of the transformed first derivative, $\left|dg/du\right|$. Root recovery near TOFs of 19 and 221 days was unstable using direct-$y_s$ contour integration. In contrast, the absolute errors in the transformed formulation remain below $10^{-12}$ AU over the entire TOF range and below $10^{-14}$ AU near TOFs of 19 and 221 days. Thus, roots near the branch point are successfully recovered. Correspondingly, the rapid derivative growth observed in the direct formulation disappears, and $\left|dg/du\right|$ remains finite in these regions. Nevertheless, the derivative remains close to zero near TOFs of 66 and 122 days even after the transformation, suggesting that this local flatness is associated with the observation geometry rather than branch-point-induced sensitivity.

The deterministic analysis indicates that the improved root-recovery robustness results from the variable transformation rather than from increasing the number of contour nodes. This interpretation applies to roots within the feasible range $0<u<\pi/2$; the exact endpoint $u=\pi/2$, corresponding to $y_s=2R_{\min}$, remains excluded.

\begin{figure}[hbtp]
    \centering
    \includegraphics[width=3.25in]{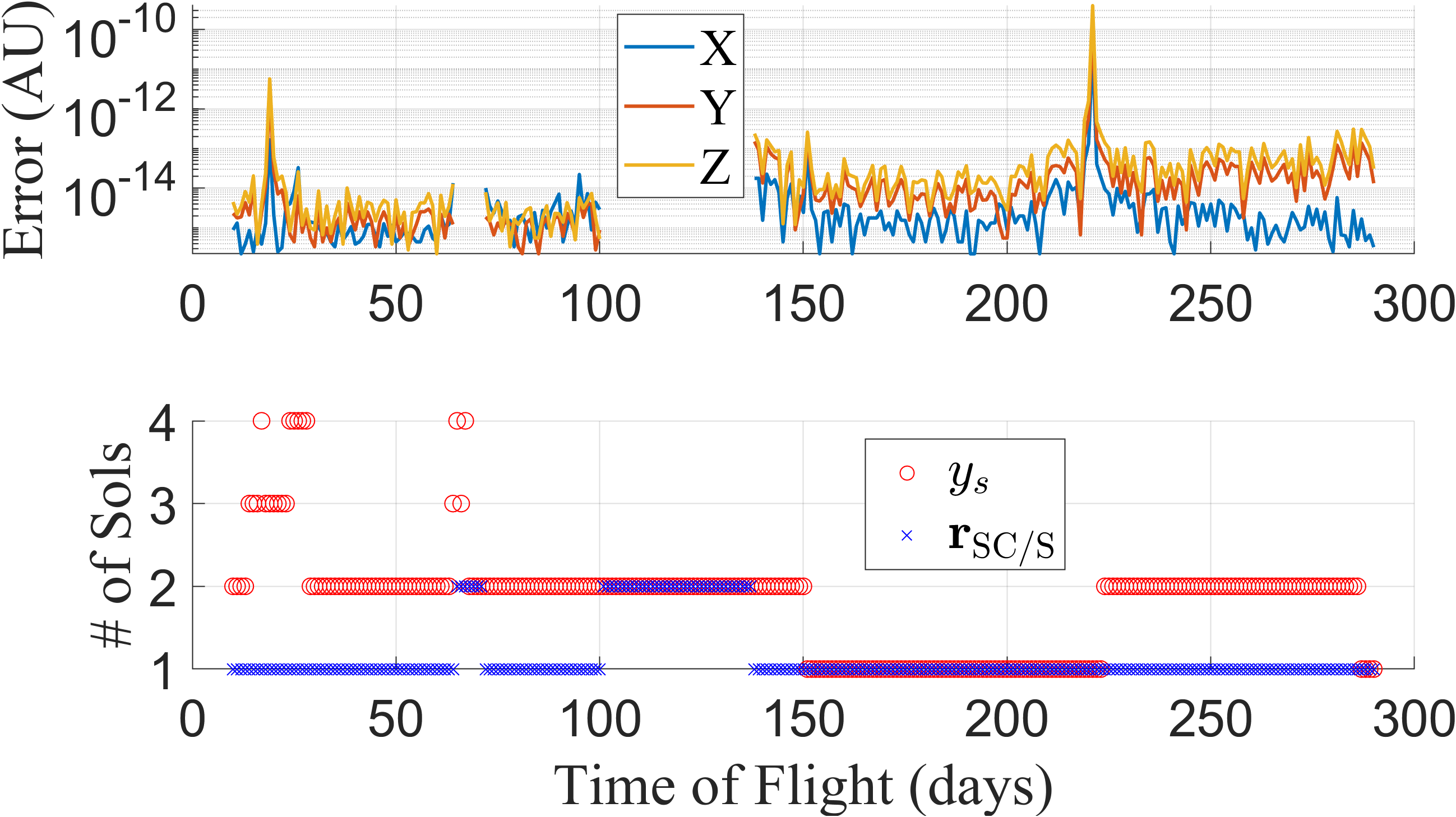}
    \caption{Noise-free inertial-position recovery using the transformed-\(u\) formulation: Cartesian position errors (top) and numbers of recovered scalar-distance and feasible inertial-position candidates (bottom).}
    \label{fig:det_position_recovery}
\end{figure}

The recovered distances are subsequently converted into inertial-position candidates through trilateration, and the Wahba/SVD consistency test reduces the number of candidates. Fig.~\ref{fig:det_position_recovery} presents the noise-free inertial-position errors at the top and the numbers of feasible distance and inertial-position candidates at the bottom. Although the distance error near a TOF of 221 days is below $10^{-14}$ AU in Fig.~\ref{fig:det_scalar_uu}, the position errors in the $X$-, $Y$-, and $Z$-components increase to approximately $10^{-10}$ AU. This result suggests that the subsequent position reconstruction may remain numerically sensitive near the branch point despite accurate scalar-root recovery.

No position error is reported near TOFs of 66 and 122 days in the top panel because two feasible inertial-position candidates remain in these regions, requiring additional information to determine a unique position. As shown in Fig.~\ref{fig:det_scalar_uu}, the multiple inertial-position candidates may be associated with the small first-derivative magnitude at these epochs. Nevertheless, the Wahba/SVD consistency test reduces the candidate set to a unique inertial position at most epochs, even when as many as four feasible distance solutions exist.

A unique value of $y_s$ is recovered primarily over the TOF range from 150 to 210 days, whereas multiple scalar roots occur over most of the remaining trajectory. Multiple inertial-position candidates remaining after the Wahba/SVD consistency test do not indicate a failure of the proposed procedure. Instead, the observation geometry admits multiple feasible solutions, showing that the consistency test does not guarantee identification of a unique solution from a single measurement epoch. This remaining ambiguity motivates the multi-epoch \texttt{ATT} and \texttt{POS} methods.

\subsection{Stochastic Scalar and Position Results}

A stochastic analysis is performed with the measurement noise modeled in Eq.~\eqref{eq:angular_measurement_errors}. The number of contour nodes for the direct-$y_s$ formulation is set to $N=250$, matching that of the transformed formulation. However, the upper-bound margins specified in Eqs.~\eqref{eq:direct_margin} and~\eqref{eq:u_endpoint_margin} remain unchanged, with $\varepsilon_b=10^{-5}$ and $\varepsilon$ selected near the machine precision, respectively. Both formulations are evaluated using 1,000 Monte Carlo trials at each TOF from 10 to 290 days.

\begin{figure}[hbtp]
    \centering
    \includegraphics[width=3.25in]{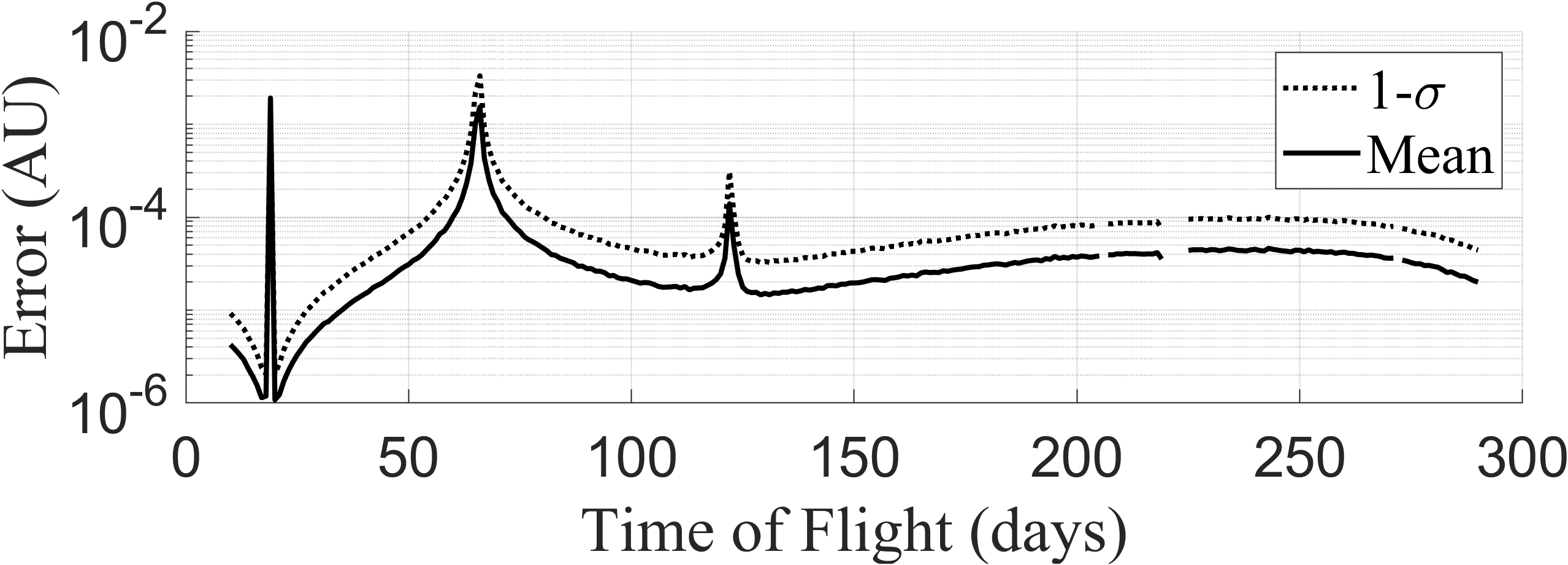}
    \caption{Stochastic scalar-root recovery using the direct-$y_s$ contour-integral formulation: mean absolute distance error (solid) and mean absolute error plus one standard deviation (dotted).}
    \label{fig:ys_stochastic}
\end{figure}

Fig.~\ref{fig:ys_stochastic} illustrates the mean absolute error in recovered distance (solid) and the mean plus one standard deviation (dotted). Root-recovery failures occur at TOFs of 206, 220--224, and 272 days. These failures indicate that the empirical upper-bound margin does not fully eliminate numerical sensitivity to the nearby branch point. Rapid error growth is observed near TOFs of 18, 66, and 122 days. The increase near a TOF of 18 days results from numerical sensitivity as the root lies near the branch point. The increases near TOFs of 66 and 122 days are instead associated with the near-zero magnitude of the first derivative, resulting in larger means and standard deviations. Unlike the localized increase near a TOF of 18 days, the error growth around TOFs of 66 and 122 days extends more continuously across neighboring TOFs rather than appearing as isolated spikes. The increased sensitivity is also consistent with the measurement-noise amplification predicted by the first-order perturbation relationship in Eq.~\eqref{eq:root_measurement_sensitivity}.

\begin{figure}[hbtp]
    \centering
    \includegraphics[width=3.25in]{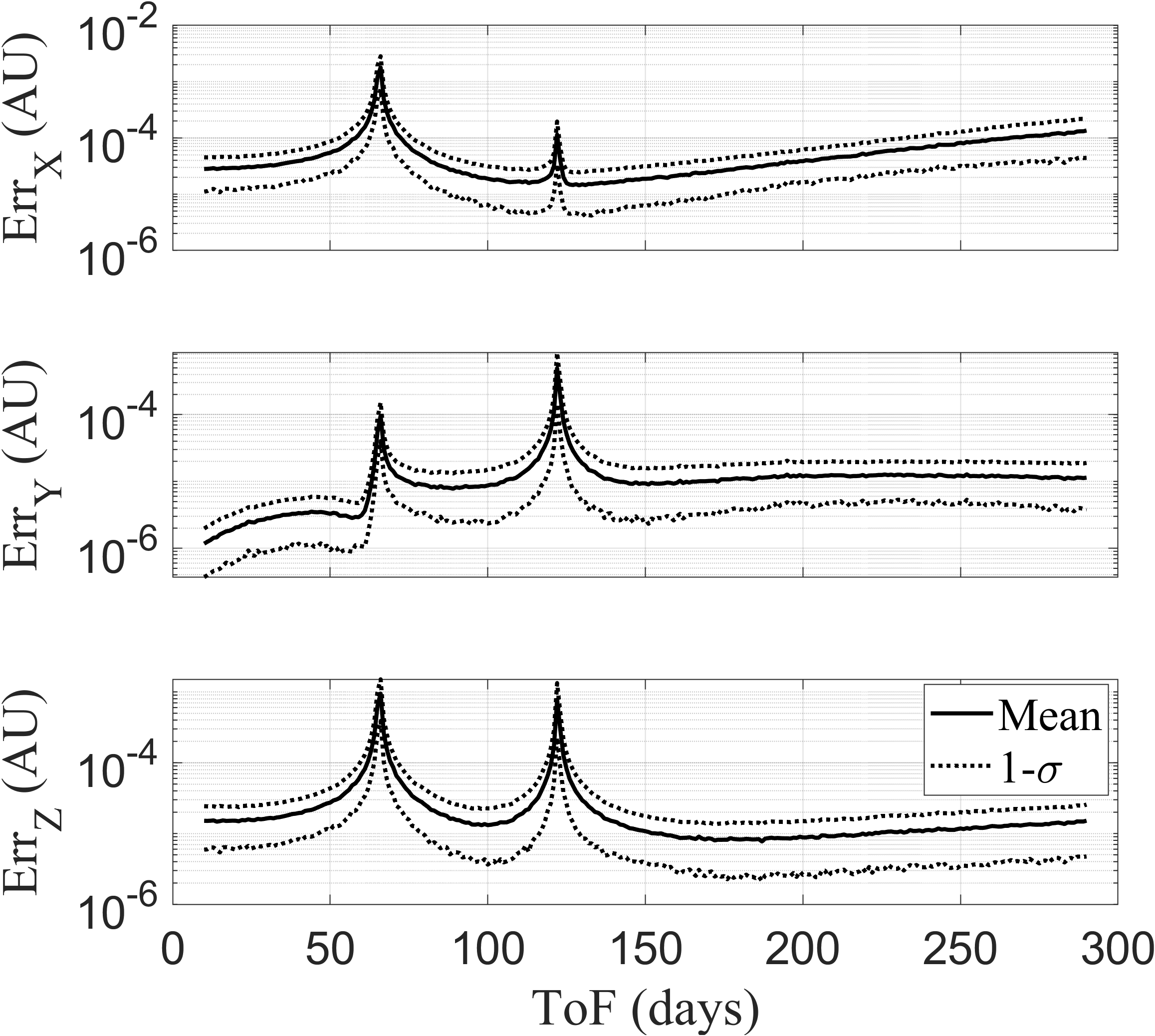}
    \caption{Stochastic inertial-position recovery using the transformed-$u$ contour-integral formulation: mean absolute error (solid) and mean absolute error plus or minus one standard deviation (dotted) for the $X$- (top), $Y$- (middle), and $Z$- (bottom) components.}
    \label{fig:uu_stochastic}
\end{figure}

Fig.~\ref{fig:uu_stochastic} presents the recovered inertial-position errors in the $X$- (top), $Y$- (middle), and $Z$- (bottom) components after the transformation to $u$. The solid and dotted curves indicate the mean and the mean plus or minus one standard deviation, respectively. The reference-matching inertial position is successfully recovered throughout the entire TOF range, demonstrating the robustness of the transformed formulation near the branch point. When multiple inertial-position candidates remain, simulation truth is used only in postprocessing to identify the reference-matching candidate for error evaluation.

As previously observed in Fig.~\ref{fig:ys_stochastic}, rapid error growth also occurs near TOFs of 66 and 122 days in Fig.~\ref{fig:uu_stochastic} and is associated with the small magnitude of the first derivative. The proposed branch-point regularization mitigates branch-point-induced numerical sensitivity in scalar-root recovery but cannot eliminate the observation-geometry-induced sensitivity described by Eq.~\eqref{eq:root_measurement_sensitivity}. This sensitivity is not characterized by the derivative magnitude alone because the overall position sensitivity also depends on how measurement perturbations affect $g$. Therefore, $\left|\partial g/\partial u\right|$ is an indicator of local conditioning rather than a complete observability metric. Systematic mitigation of this remaining sensitivity is left for future work; in practice, selecting a different triplet of celestial bodies may provide more favorable observation geometry.

\subsection{Complete Initial Orbit Determination Results}

Two representative cases are presented for the complete IOD procedure. The first is a nominal case at a TOF of 15 days, which was presented in the preliminary conference version of this work~\cite{choi2026deep-space}, and the second is a geometry-sensitive case at a TOF of 66 days. For each case, 5,000 Monte Carlo trials are performed using the measurement-noise model in Eq.~\eqref{eq:angular_measurement_errors}. A one-day measurement interval is used; therefore, the reported results correspond to the second measurement epochs at TOFs of 16 and 67 days, respectively.

\begin{figure}[hbtp]
    \centering
    \includegraphics[width=3.25in]{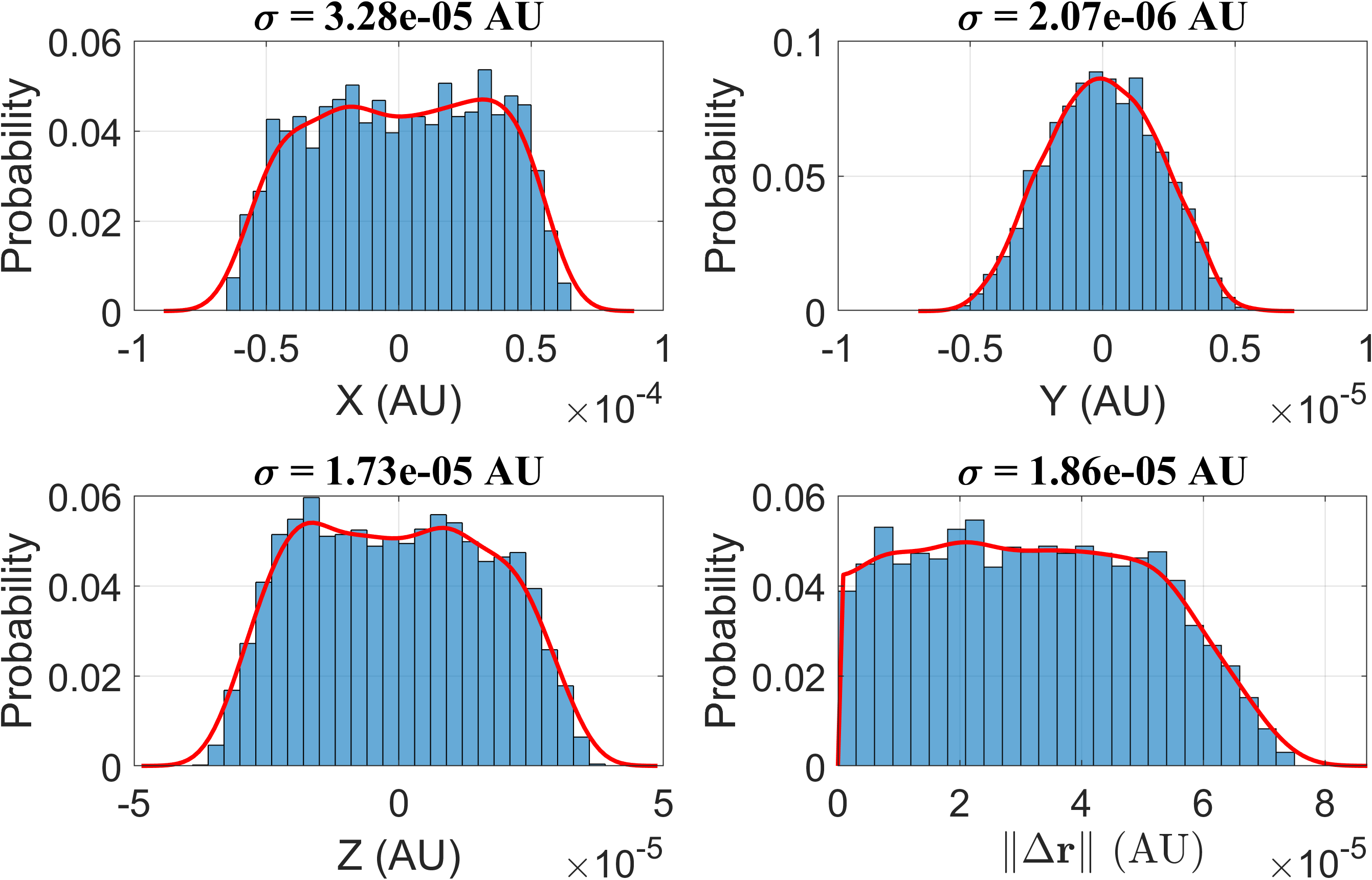}
    \caption{Complete-IOD position-error distributions with kernel-density estimates at a TOF of 16 days for the case beginning at a TOF of 15 days: $X$- (top left), $Y$- (top right), and $Z$- (bottom left) components and total position-error magnitude (bottom right).}
    \label{fig:iod_tof15_pos}
\end{figure}

Fig.~\ref{fig:iod_tof15_pos} illustrates the complete-IOD position-error distributions with kernel-density estimates at a TOF of 16 days for the case beginning at a TOF of 15 days. The Wahba/SVD consistency test reduces the position candidates to unique inertial positions at TOFs of 15 and 16 days. Consequently, the reconstructed positions define a unique position sequence, after which Lambert's problem is solved to recover the corresponding velocities. The componentwise error means are close to zero, and the uncertainties are generally of order $10^{-5}$ AU. The $Y$-component error exhibits an approximately Gaussian distribution. Although the $X$- and $Z$-component errors exhibit weak bimodality, the separation between the two modes is small; therefore, they may still be reasonably approximated by single Gaussian distributions.

\begin{figure}[hbtp]
    \centering
    \includegraphics[width=3.25in]{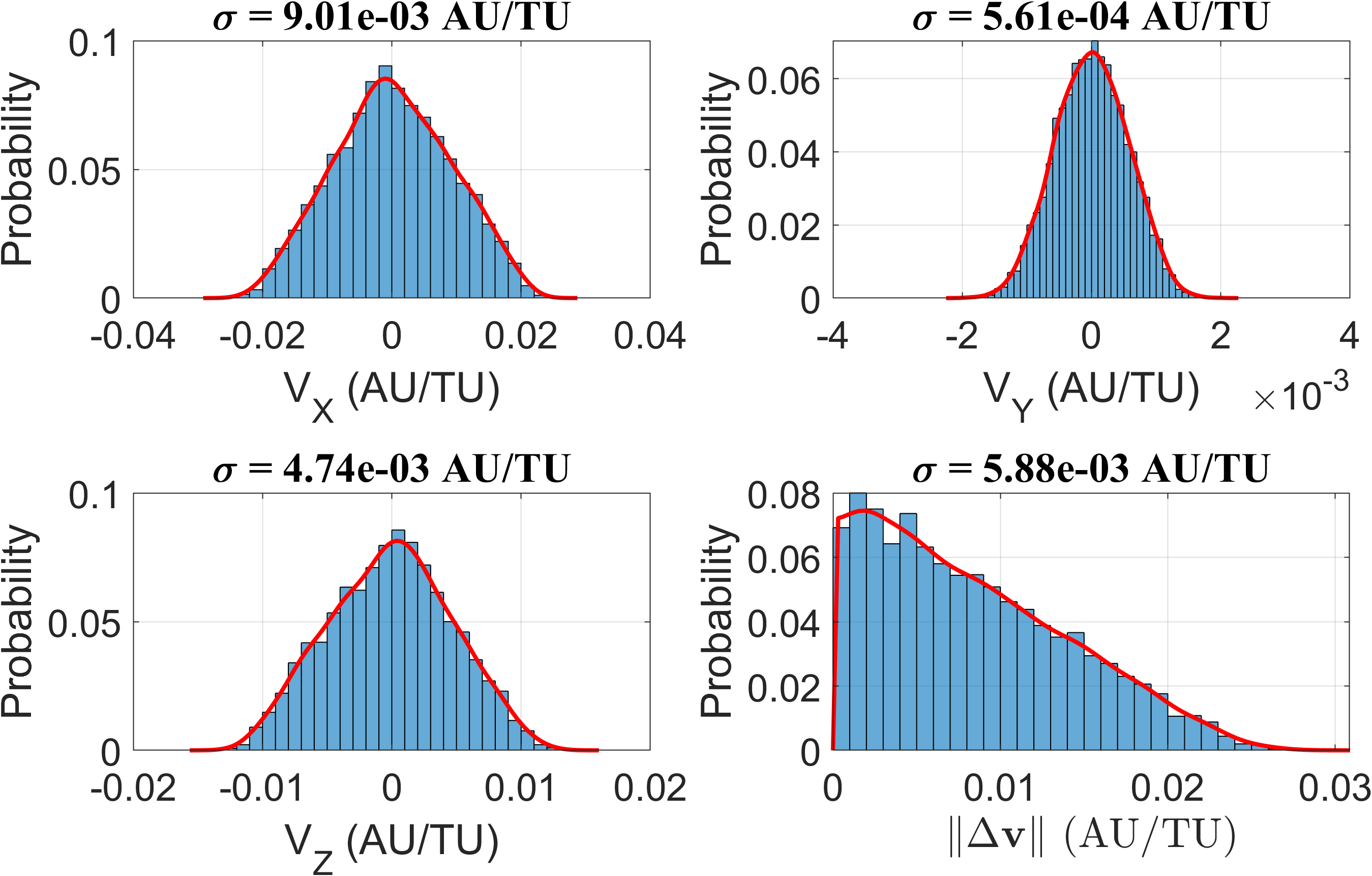}
    \caption{Complete-IOD velocity-error distributions with kernel-density estimates at a TOF of 16 days for the case beginning at a TOF of 15 days: $X$ (top left), $Y$ (top right), and $Z$ (bottom left) components and total velocity-error magnitude (bottom right).}
    \label{fig:iod_tof15_vel}
\end{figure}

Fig.~\ref{fig:iod_tof15_vel} illustrates the corresponding velocity-error distributions for the $X$-, $Y$-, and $Z$-components and the total velocity-error magnitude. Similar to the position-error distributions, the componentwise error means are close to zero. The uncertainties are generally of order $10^{-3}$ AU/TU. In contrast to the position-error distributions, the componentwise velocity errors appear more nearly Gaussian and exhibit no clear multimodality.

Although the componentwise position and velocity errors are centered near zero in Figs.~\ref{fig:iod_tof15_pos} and~\ref{fig:iod_tof15_vel}, the total error magnitudes, $\|\Delta\mathbf{r}\|=\|{\mathbf{r}}-\mathbf{r}^{\mathrm{true}}\|$ and $\|\Delta\mathbf{v}\|=\|{\mathbf{v}}-\mathbf{v}^{\mathrm{true}}\|$, are nonnegative and therefore generally have positive means. The position-error magnitude includes both radial and directional errors and is distinct from the signed scalar-distance error (${y}_s-y_s^{\mathrm{true}}$). Consequently, the positive means of the total position- and velocity-error magnitudes do not indicate systematic estimation biases. In this case, the distributions of these error magnitudes appear roughly similar in shape to half-normal distributions.

In the second representative complete-IOD case, beginning at a TOF of 66 days, multiple inertial-position candidates satisfy the Wahba/SVD consistency test at both measurement epochs. Therefore, the \texttt{ATT} method is used to select the candidate sequence that minimizes the relative attitude variation between the two epochs. In the simulation, the 3--1--3 Euler angles change from $(30^\circ,-45^\circ,120^\circ)$ at the first measurement epoch to $(29^\circ,-46^\circ,119^\circ)$ at the second over the one-day measurement interval. Thus, the test includes a varying attitude rather than assuming an exactly constant attitude.

\begin{figure}[hbtp]
    \centering
    \includegraphics[width=3.25 in]{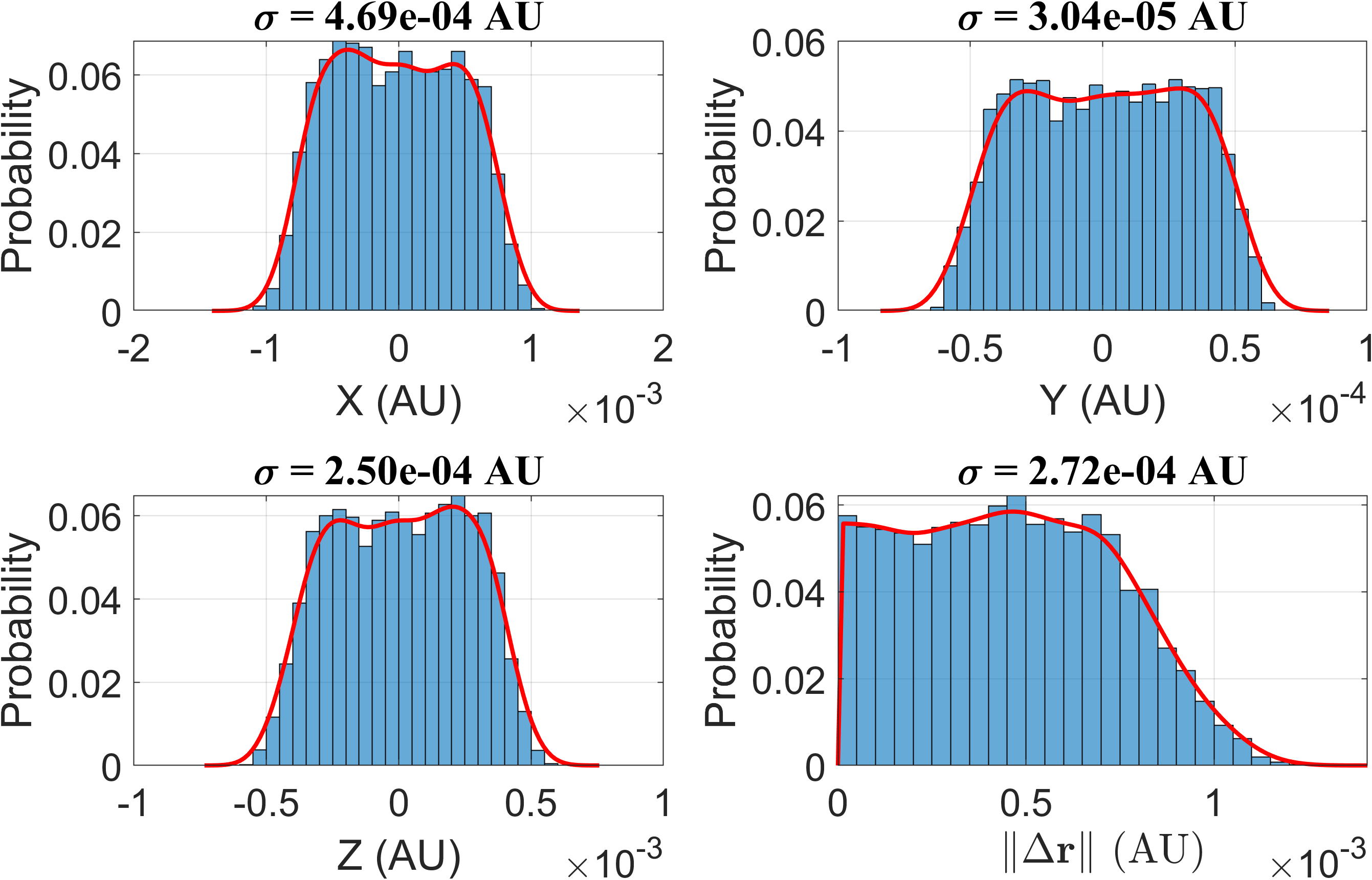}
    \caption{Complete-IOD position-error distributions with kernel-density estimates at a TOF of 67 days for the case beginning at a TOF of 66 days: $X$- (top left), $Y$- (top right), and $Z$- (bottom left) components and total position-error magnitude (bottom right).}
    \label{fig:iod_tof66_pos}
\end{figure}

\begin{figure}[hbtp]
    \centering
    \includegraphics[width=3.25 in]{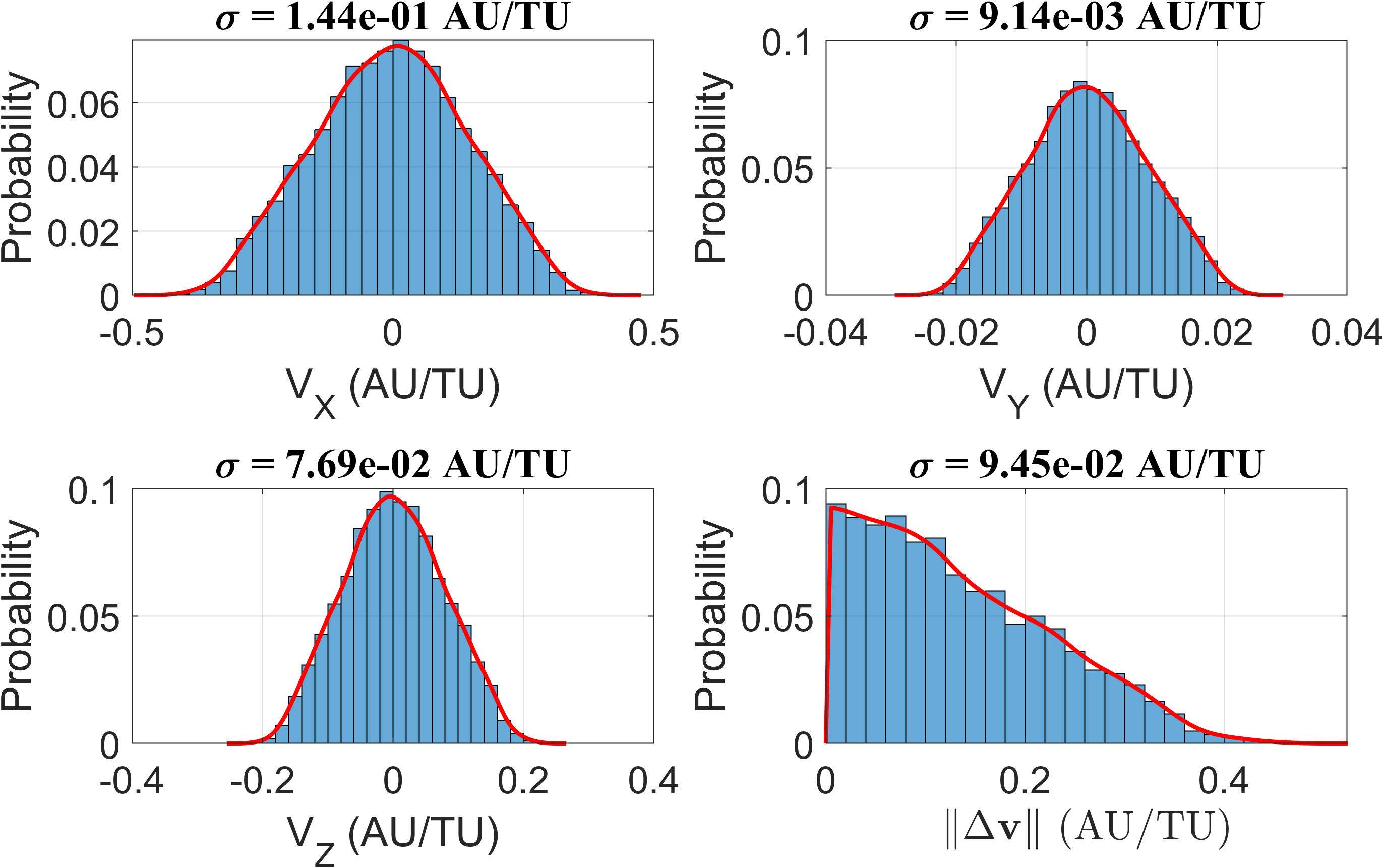}
    \caption{Complete-IOD velocity-error distributions with kernel-density estimates at a TOF of 67 days for the case beginning at a TOF of 66 days: $X$- (top left), $Y$- (top right), and $Z$- (bottom left) components and total velocity-error magnitude (bottom right).}
    \label{fig:iod_tof66_vel}
\end{figure}

The resulting position- and velocity-error distributions are illustrated in Figs.~\ref{fig:iod_tof66_pos} and~\ref{fig:iod_tof66_vel}, respectively. The componentwise position- and velocity-error distributions are both centered near zero, similar to the results for the previous case. Although the position-error distributions, including that of the $Y$-component, exhibit weak bimodality, the separation between the modes is sufficiently small for each distribution to be reasonably approximated by a single Gaussian distribution. In contrast, the componentwise velocity-error distributions appear clearly unimodal and approximately Gaussian. Similar to the previous case, the total error magnitudes for both position and velocity are nonnegative and have positive means. These positive means result from taking vector norms and do not indicate systematic estimation biases.

The primary difference between the two representative cases is the level of uncertainty. The position-error uncertainties increase from order $10^{-5}$ AU in the first case to order $10^{-4}$ AU in the second case. Similarly, the velocity-error uncertainties increase from order $10^{-3}$ AU/TU to order $10^{-1}$ AU/TU. These larger uncertainties reflect the greater sensitivity of the second case to measurement-noise perturbations and are consistent with its smaller first-derivative magnitude. Thus, the \texttt{ATT} method successfully selects the candidate sequence, but it cannot eliminate the noise amplification associated with the observation geometry. The larger relative increase in velocity uncertainty further suggests that the recovered velocity is more sensitive than the position to geometry-induced noise amplification in this case.

Under the same conditions for the case beginning at a TOF of 66 days, the \texttt{POS} method produces the same position-error results as the \texttt{ATT} method. When the measurement interval is reduced to $\Delta t=0.3$ days, the \texttt{POS} method successfully identifies the correct position sequences. However, when the interval is further reduced to $\Delta t=0.2$ days, the method fails to distinguish the correct sequences. Therefore, the \texttt{POS} method requires a sufficiently long measurement interval for dynamically inconsistent candidate sequences to deviate enough to be distinguished.

From an operational perspective, the \texttt{ATT} method may be more practical because it requires only two measurement epochs. In addition, it does not solve Lambert's problem for every candidate sequence and therefore requires less computation. Moreover, given that early determination of the spacecraft state is generally desirable, the \texttt{ATT} method offers a further advantage with a short observation interval, during which the small-attitude-variation assumption is more likely to remain valid. For these reasons, the \texttt{ATT} method may be preferred when the spacecraft attitude is expected to remain constant or vary only slightly. However, the method may become unreliable for a tumbling spacecraft or one undergoing a large attitude maneuver. In such cases, the \texttt{POS} method provides an alternative. Thus, the \texttt{ATT} and \texttt{POS} methods provide complementary ambiguity-resolution strategies.

Regarding the uncertainty distributions, although the angular measurement noise is uniformly distributed, the resulting componentwise position and velocity errors appear approximately Gaussian in the cases examined. In contrast, the total position- and velocity-error magnitudes exhibit nonnegative, one-sided distributions that are roughly similar in shape to half-normal distributions.

\begin{figure}[hbtp]
    \centering
    \includegraphics[width=3.25 in]{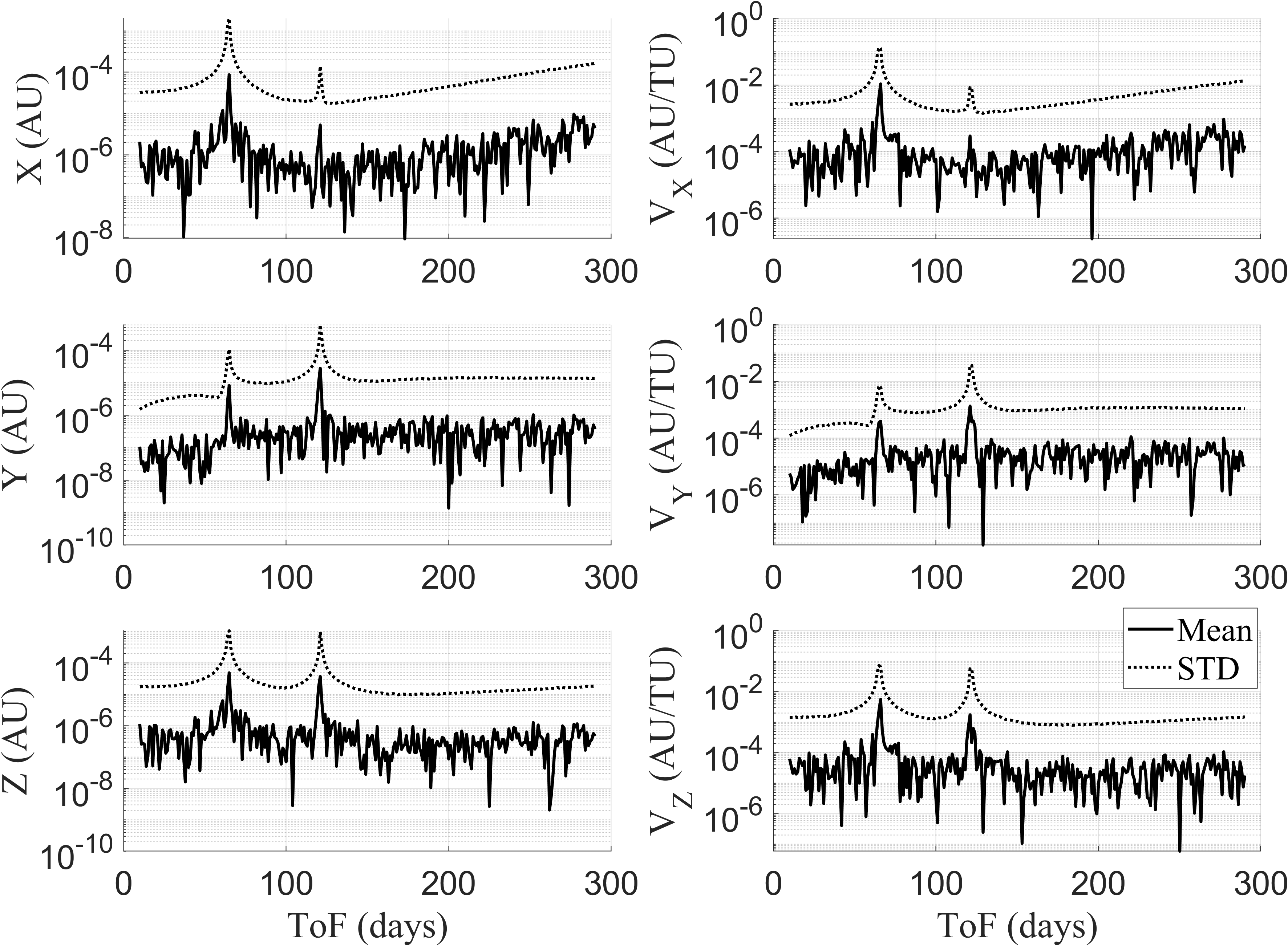}
    \caption{Full-trajectory IOD performance from 1000 Monte Carlo trials per TOF over 10--290 days using \texttt{ATT}: the componentwise position errors on the left and velocity errors on the right, with the $X$-, $Y$-, and $Z$- components shown from top to bottom}
    \label{fig:iod_full_trajectory}
\end{figure}

Finally, the full-trajectory performance is evaluated at TOFs from 10 to 290 days at one-day intervals using 1,000 Monte Carlo runs at each TOF. When multiple inertial-position candidates remain, the \texttt{ATT} and \texttt{POS} methods are applied independently. Fig.~\ref{fig:iod_full_trajectory} illustrates the componentwise position errors on the left and the velocity errors on the right obtained using the \texttt{ATT} method. From top to bottom, the panels present the $X$-, $Y$-, and $Z$-component errors, respectively, and the solid and dotted curves indicate the mean and standard deviation.

Although Fig.~\ref{fig:iod_full_trajectory} is generated using the \texttt{ATT} method, the \texttt{POS} method produces the same results under the tested settings; therefore, its plots are omitted for brevity. Consistent with the previous analysis, the errors increase near TOFs of 66 and 122 days, where the first-derivative magnitude $\left|\partial g/\partial u\right|$ becomes small. However, these peaks are confined to narrow TOF ranges. Subsequent sequential state estimation may mitigate these localized increases in error.

Over most of the trajectory, the absolute componentwise means and standard deviations are below $1.0\times10^{-6}$ AU and $1.0\times10^{-4}$ AU, respectively, for position and below $1.0\times10^{-4}$ AU/TU and $1.0\times10^{-2}$ AU/TU, respectively, for velocity. These uncertainty levels depend on the assumed angular-measurement errors. Regarding root-recovery robustness, no recovery gaps occur around TOFs of 19 and 221 days, where the solutions lie near the branch point. This demonstrates that the transformed formulation remains effective within the complete IOD procedure under the tested settings.

\subsection{Analysis of Ill-Conditioned Geometries}

\begin{figure}[hbtp]
    \centering
    \includegraphics[width=3.15in]{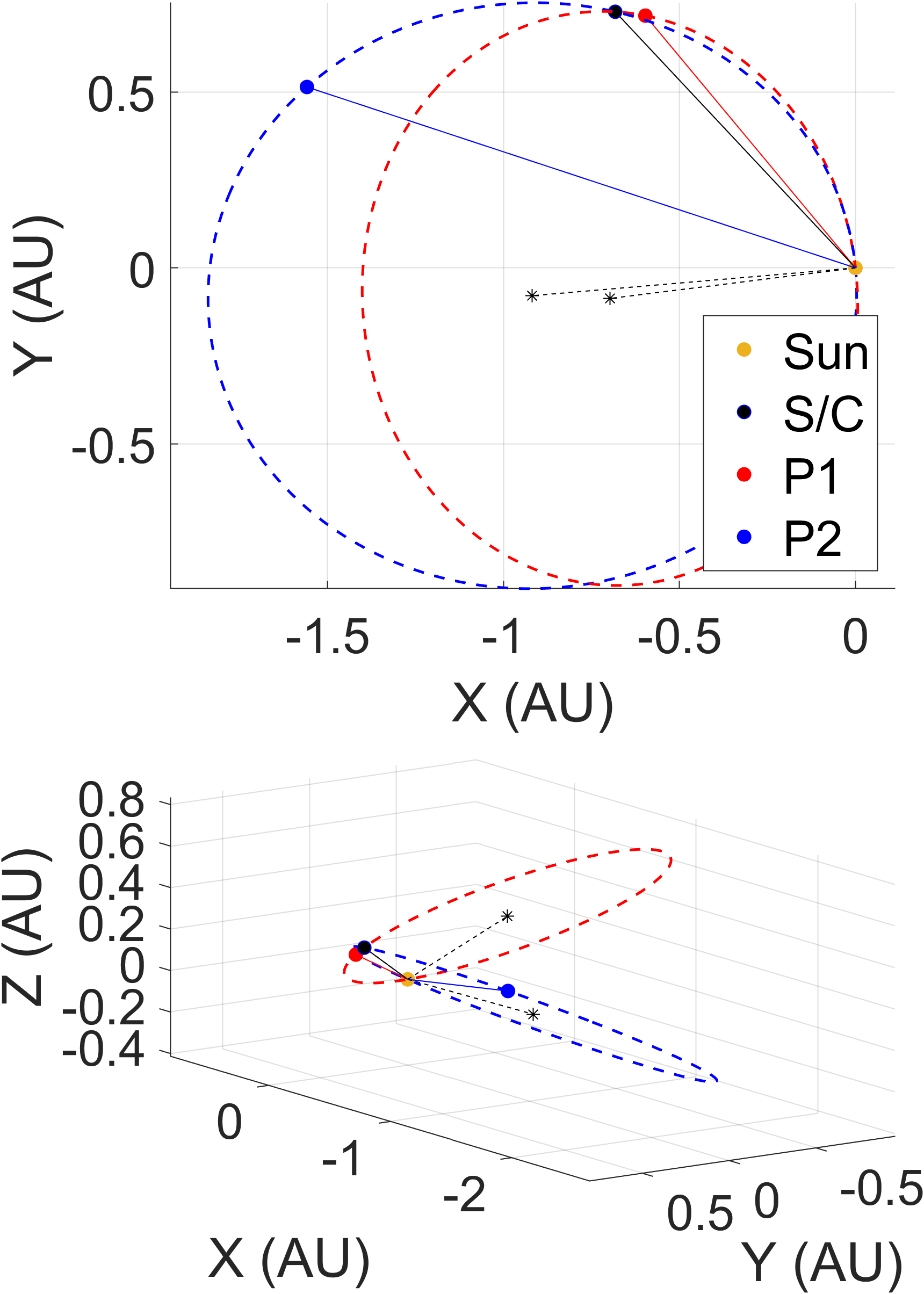}
    \caption{Ill-conditioned geometry at a TOF of 66 days: top view (top) and side view (bottom).}
    \label{fig:tof66_geometry}
\end{figure}

Two ill-conditioned geometries are further analyzed without measurement noise. The first case occurs at a TOF of 66 days, where the first derivative $\partial g/\partial u$ has a small magnitude. The observation geometry is illustrated in Fig.~\ref{fig:tof66_geometry}, with the top view at the top and the side view at the bottom. At this epoch, the positions of Earth ($P_1$), Mars ($P_2$), and the spacecraft are $\mathbf{r}_1=[-0.5969,\,0.7166,\,0.3107]^T$ AU, $\mathbf{r}_2=[-1.558,\,0.5139,\,0.2779]^T$ AU, and $\mathbf{r}_{\mathrm{SC}}=[-0.6825,\,0.7276,\,0.360]^T$ AU, respectively. Although the spacecraft is located near Earth, the two observation planes, S/C--Sun--Earth and S/C--Sun--Mars, remain distinct.

\begin{figure*}[hbtp]
    \centering
    \includegraphics[width=\textwidth]{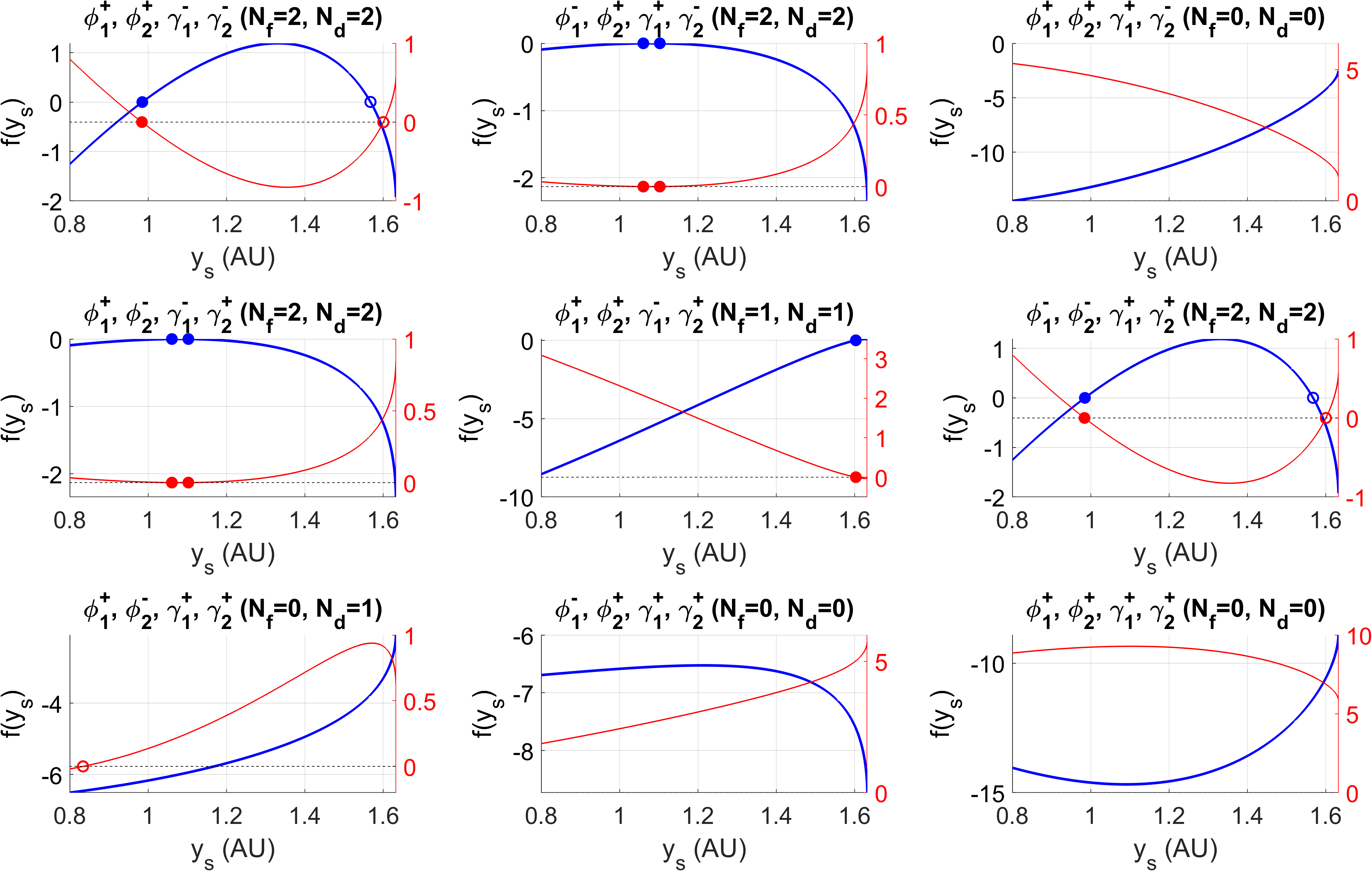}
    \caption{Profiles of the scalar equation $f(y_s)$ (blue) and geometric-consistency residual $D(y_s)$ (red) for the geometry at a TOF of 66 days under the nine sign combinations; filled markers indicate common roots.}
    \label{fig:tof66_ambiguity}
\end{figure*}

Fig.~\ref{fig:tof66_ambiguity} illustrates the behavior of $f(y_s)$ and $D(y_s)$ for all nine possible sign combinations. The superscript on each angle denotes its selected sign, and $N_f$ and $N_d$ indicate the numbers of roots of the respective functions. A feasible distance must satisfy both $f(y_s)=0$ and $D(y_s)=0$. In this figure, roots satisfying both equations are marked by filled circles, whereas roots satisfying only one equation are marked by open circles. The specified search interval is $[0.8,2.0]$ AU, but the upper bound is limited by the branch point; therefore, the effective search interval is approximately $[0.8,1.633]$ AU.

According to Fig.~\ref{fig:tof66_ambiguity}, four feasible roots exist. For the sign vector $\mathbf{s}=[s_{\phi_1},s_{\phi_2},s_{\gamma_1},s_{\gamma_2}]=[+1,+1,-1,-1]$, the recovered distance is $0.985$ AU, whereas $\mathbf{s}=[+1,+1,-1,+1]$ yields a distance of $1.603$ AU. For the sign vector $\mathbf{s}=[-1,+1,+1,-1]$, two nearby distances, $1.061$ and $1.103$ AU, are recovered. The proximity of the roots is consistent with the locally flat behavior of $f(y_s)$ and the small first-derivative magnitude previously observed at this epoch. Therefore, at least one of these roots is expected to correspond to the true simulated spacecraft distance.

Following trilateration, the Wahba/SVD consistency test retains two inertial-position candidates:
\begin{equation}
\begin{aligned}
\mathbf{r}_{\mathrm{SC}}^{\mathrm{true}} &= [-0.6825,\,0.7276,\,0.360]^T\ \mathrm{AU},\\
\mathbf{r}_{\mathrm{SC}}^{\mathrm{alt}} &= [-0.7329,\,0.7284,\,0.3856]^T\ \mathrm{AU}.
\end{aligned}
\end{equation}
These candidates correspond to the distances $1.061$ and $1.103$ AU, respectively, with the same sign vector of $\mathbf{s}=[-1,+1,+1,-1]$. Although the first candidate corresponds to the simulation truth, both candidates have small Wahba residuals and reproduce the body-frame LOS measurements. As expected from the locally flat behavior of the scalar function and its small first-derivative magnitude, both nearby roots yield feasible inertial-position candidates.

To further analyze the inertial-position ambiguity, the alternative candidate $\mathbf{r}_{\mathrm{SC}}^{\mathrm{alt}}$ is treated as the simulated true position, and the analysis is repeated. In this case, although the LOS vectors in the inertial frame are different, their pairwise inner products are identical up to numerical precision. After this setup, the profiles of $f(y_s)$ and $D(y_s)$ for all nine sign combinations are numerically indistinguishable from those shown in Fig.~\ref{fig:tof66_ambiguity}. The effective upper bound and recovered candidate set also remain identical; only the candidate designated as the simulated truth is exchanged. This simulation confirms that the ambiguity between the two inertial-position candidates arises from the observation geometry under unknown attitude rather than from numerical instability in the proposed method.

\begin{figure}[hbtp]
    \centering
    \includegraphics[width=3.25in]{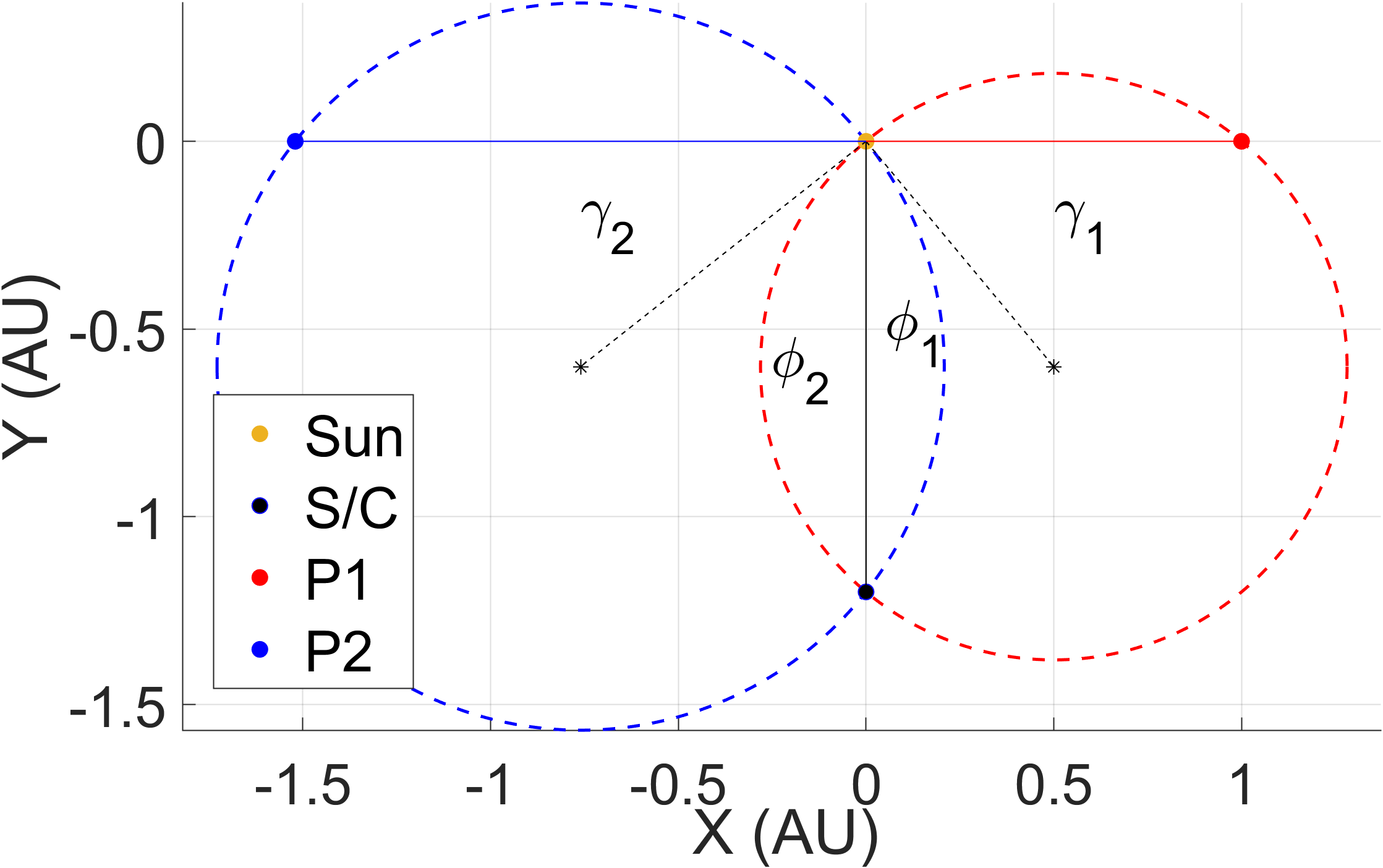}
    \caption{Degenerate coplanar ($B=0^\circ$) and collinear-opposition ($\theta=180^\circ$) geometry.}
    \label{fig:limiting_B_geometry}
\end{figure}

The second representative ill-conditioned geometry is an intentionally constructed coplanar observation case without noise. The configuration is defined by $\mathbf{r}_1=[1,\,0,\,0]^T$ AU, $\mathbf{r}_2=[-1.52,\,0,\,0]^T$ AU, and $\mathbf{r}_{\mathrm{SC}}=[0,\,-1.2,\,0]^T$ AU, giving the true distance $y_s=1.2$ AU, as illustrated in Fig.~\ref{fig:limiting_B_geometry}. This configuration is more severely degenerate because, in addition to coplanarity with $B=0^\circ$, it satisfies the collinear-opposition condition $\theta=180^\circ$.

\begin{figure*}[hbtp]
    \centering
    \includegraphics[width=\textwidth]{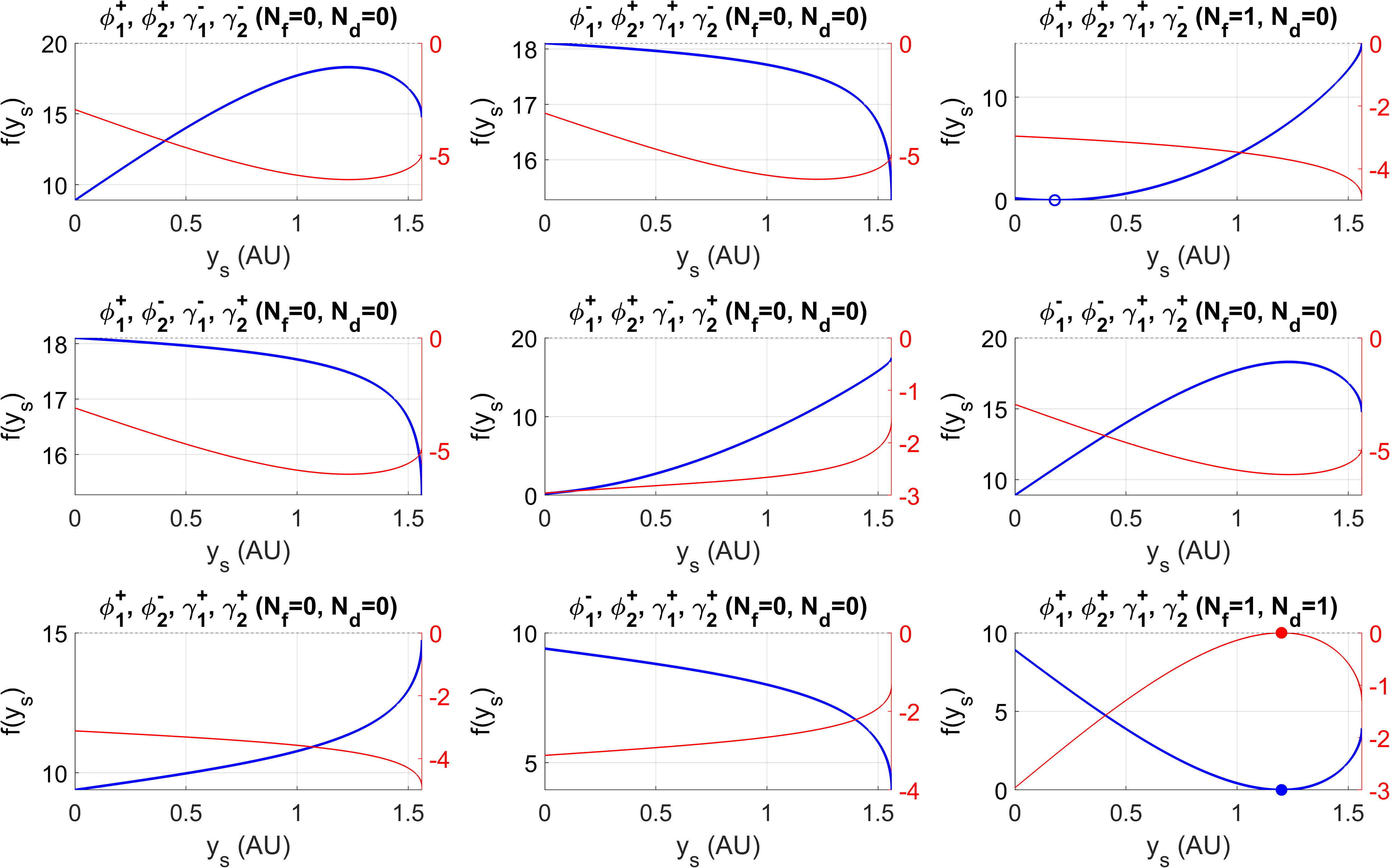}
    \caption{Profiles of the scalar equation $f(y_s)$ (blue) and geometric-consistency residual $D(y_s)$ (red) for a coplanar ($B=0^\circ$) and collinear-opposition ($\theta=180^\circ$) geometry under the nine admissible sign combinations; filled markers indicate common roots.}
    \label{fig:limiting_B_ambiguity}
\end{figure*}

Figure~\ref{fig:limiting_B_ambiguity} presents the profiles of $f(y_s)$ and $D(y_s)$ for the coplanar ($B=0^\circ$) and collinear-opposition ($\theta=180^\circ$) geometry under the nine sign combinations. For the sign vector $\mathbf{s}=[+1,+1,+1,+1]$, one feasible root occurs at the true value $y_s=1.2$ AU. This solution is a repeated root with algebraic multiplicity two and satisfies both $f(y_s)=0$ and $df/dy_s=0$.

Although the argument principle correctly counts its algebraic multiplicity, the numerical recovery or root-finding of repeated roots or nearly repeated roots can be sensitive to geometric perturbations, measurement errors, and roundoff errors. These perturbations may split the repeated root into two nearby simple roots. Nevertheless, for this noise-free test case, the transformed-$u$ contour-integral formulation successfully recovers two coincident roots at $y_s=1.2$ AU, consistent with the algebraic multiplicity of two.

The presented ill-conditioned geometry combines coplanarity with the collinear-opposition condition, resulting in a repeated root. Because the two conditions are imposed simultaneously, their individual effects cannot be identified from this case alone. To distinguish their effects, the collinear-opposition condition is perturbed from $\theta=180^\circ$ while coplanarity, $B=0^\circ$, is retained. The repeated root then splits into two distinct but nearby roots. This result demonstrates that coplanarity alone is insufficient to produce the repeated root or $df/dy_s=0$ in this configuration. Instead, the repeated root and local flatness are associated with the more restrictive collinear-opposition geometry.

This interpretation is also consistent with the scalar equation. In Eq.~\eqref{eq:scalar_f_ys}, $\hat{\mathbf{n}}_1\cdot\hat{\mathbf{n}}_2=\cos B$ reduces to $+1$ or $-1$ when $B=0^\circ$ or $180^\circ$, respectively. Provided that the observation-plane normal vectors can be constructed, Eq.~\eqref{eq:scalar_f_ys} and its analytical derivative remain well defined. The previous study noted that coplanarity can lead to ill-conditioning because the corresponding spherical trigonometry becomes degenerate~\cite{choi2026ambiguity}. The current analysis further clarifies that coplanarity alone does not necessarily render the proposed method inapplicable. Therefore, the proposed method remains applicable to both coplanar and collinear-opposition geometries, although root recovery can become numerically sensitive in the latter because of the repeated root.

Because an exact collinear-opposition alignment of three celestial bodies is unlikely to occur at a given measurement epoch, this ill-conditioned geometry is not expected to be a common operational limitation. Even when three celestial bodies are not exactly collinear, a near-collinear geometry may bring two roots close together and increase their sensitivity to numerical errors. However, the relative geometry changes with time, so measurements at a nearby epoch may no longer exhibit the same near-collinear sensitivity.

\section{Conclusion}
\label{sec:7conclusion}

This study develops a contour-integral framework for angles-only deep-space navigation and initial orbit determination. The proposed approach does not require a priori knowledge of the spacecraft position, velocity, distance, or attitude. Numerical analyses of an Earth--Mars transfer show that the direct-distance contour-integral formulation eliminates the need for a pointwise initial guess but becomes numerically unstable when roots lie near the branch point. The sine-based transformation improves root-recovery robustness in these cases by regularizing the branch-point behavior. However, the transformation cannot eliminate geometry-dependent sensitivity associated with small first-derivative magnitudes. The Wahba/SVD consistency test substantially reduces the number of inertial-position candidates produced by trilateration, in some cases from eight candidates to a unique solution. The remaining ambiguity after the consistency test is successfully resolved in the representative IOD cases using either of the complementary multi-epoch \texttt{ATT} and \texttt{POS} methods. Although the angular measurement noise is uniformly distributed, the resulting componentwise position and velocity errors appear approximately Gaussian. The analysis of ill-conditioned geometries further demonstrates the applicability of the proposed method. Coplanarity alone does not necessarily produce a repeated root, whereas the more restrictive collinear-opposition geometry produces repeated-root sensitivity in the constructed case. Further investigation and mitigation of the remaining geometry-dependent sensitivity are left for future work.



\section*{Acknowledgments}
\noindent This paper is based upon work supported by NASA Established Program to Stimulate Competitive Research (EPSCoR) under Award Number 80NSSC24M0110. The first author extends gratitude to the Korean Ministry of Education for their financial support throughout this research as a participant in the Korean Government Scholarship Program for Study Overseas. An AI tool, ChatGPT, was used solely to assist with grammar and language editing of the manuscript.

\bibliography{sample}

\end{document}